\documentclass[manuscript,screen,review=false]{acmart}

\usepackage[T1]{fontenc}
\usepackage{graphicx}
\usepackage{subcaption}
\usepackage{color}
\usepackage{textcomp}
\usepackage{enumitem}
\usepackage{csquotes}
\usepackage{hyperref}
\usepackage{amsmath} % for aligned environment
\usepackage{hyperref}
\usepackage{natbib}

\usepackage{caption} % 调节标题的距离
\usepackage{tabularx}
\usepackage{float}
\usepackage{array}  % 对齐
\usepackage{booktabs} %调整表格线与上下内容的间隔
\usepackage{multirow}
\usepackage{makecell}
\usepackage{arydshln} % 负责画虚线的包
\usepackage{todonotes}
\usepackage{eurosym}
\usepackage{subcaption}

\usepackage{xcolor}

\usepackage{balance} % F: added this to balance the end

\usepackage{siunitx}

\AtBeginDocument{%
  }

\setcopyright{none}
\begin{document}

\title{Touch Is Not Enough: Context-Dependent
Interpretation and Prediction of Affective Haptics}


\author{Qiaoqiao Ren}
\authornote{Corresponding author.}
\email{qren@kth.se}
\affiliation{%
  \institution{KTH Royal Institute of Technology}
  \city{Stockholm}
  \country{Sweden}
}
\affiliation{%
  \institution{Ghent University -- imec}
  \city{Ghent}
  \country{Belgium}
}

\author{Yuanbo Hou}
\affiliation{%
  \institution{University of Oxford}
  \city{Oxford}
  \country{United Kingdom}}
\email{yuanbo.hou@eng.ox.ac.uk}

\author{Madeline Balaam}
\affiliation{%
  \institution{KTH Royal Institute of Technology}
  \city{Stockholm}
  \country{Sweden}}
\email{balaam@kth.se}

\author{Tony Belpaeme}
\affiliation{%
  \institution{Ghent University -- imec}
  \city{Ghent}
  \country{Belgium}}
\email{Tony.Belpaeme@ugent.be}

\renewcommand{\shortauthors}{Ren et al.}

\begin{abstract}

Affective interaction is an embodied and situated process in which emotional meaning emerges through interaction rather than isolated sensory signals. Although affective computing has extensively examined visual and auditory cues, the role of haptic feedback in situational emotional contexts and its differential contribution across affective dimensions remains insufficiently understood. This study examines how situational context shapes the perception of robotic haptic feedback across arousal, valence, and dominance. The findings concern two selected vibration patterns representing anger and comfort. In a controlled experiment, 32 participants viewed video scenarios in which a humanoid robot experienced 6 different contexts, followed by vibrotactile stimulation delivered through a wearable vibration sleeve. Participants rated the robot’s perceived emotional state under three conditions: video-only, haptics-only, and combined video and haptics. Findings show dimension-specific and asymmetric integration patterns. Perceived valence showed context-dependent haptic differences, while dominance was associated with both situational context and haptic pattern. In contrast, perceived arousal differed consistently between the two patterns while retaining contextual variation. Based on these findings, a dimension-specific affect prediction model is proposed to capture the asymmetric contributions of contextual and haptic signals. The model improves prediction accuracy compared to uniform multimodal fusion approaches, highlighting the importance of context-aware haptic integration in affective human–robot interaction.

\end{abstract}




\maketitle

\section{Introduction}

Emotions are central to human experience and shape how people engage with others and interpret the world around them. In Human-Computer Interaction (HCI) and Human-Robot Interaction (HRI), growing attention has been given to the view that emotions are not merely internal cognitive states, but are also context-dependent, embodied, and dynamically constructed through interaction \cite{dourish2001action}\cite{battarbee2004co}. Traditional affective computing has largely focused on recognizing and classifying emotions based on predefined models, such as Ekman’s six basic emotions \cite{ekman1999basic} and Russell’s circumplex model \cite{russell1980circumplex}. More recent work in affective interaction has emphasized that emotions emerge through bodily experience, social context, and multimodal interaction \cite{ahmadpour2025affective}.

One underexplored modality in affective interaction is touch \cite{eid2015affective}. While visual and auditory cues have dominated in affective computing research, haptic feedback plays a crucial role in emotional communication \cite{van2015social}. Humans frequently use touch to express and perceive emotions, from a comforting pat on the back to a gentle stroke or a reassuring squeeze \cite{suvilehto2023and}. Psychological and neuroscientific research suggests that affective touch is fundamental to social bonding, emotional regulation, and communication \cite{gallace2014touch}. Studies in human-human interaction have demonstrated that different types of touch (e.g., stroking, pressing, squeezing, tapping) convey distinct emotional meanings \cite{app2011nonverbal}. 

In HRI, affective touch has been explored primarily in therapeutic and assistive applications \cite{yohanan2012role}. For example, socially assistive robots such as PARO (a robotic seal designed for elderly care) provide comfort through tactile interaction \cite{wada2007living}. However, much of the existing research on haptic feedback in robotics has focused on sensory augmentation rather than emotional communication \cite{shull2015haptic}. Some studies have investigated how robots can convey emotions through haptic modalities, varying touch intensity, duration, and rhythm \cite{ yohanan2012role}. And previous research indicates that human-robot tactile interaction could influence people's behaviour and attitudes \cite{ren2024tactile}\cite{ren2023behavioural}. Furthermore, emotional cues in visual and haptic modalities have been examined in relation to multimodal emotion perception \cite{akshita2015towards}. These studies suggest that haptic signals can effectively communicate emotions, but they do not fully address the situational and contextual factors that influence the interpretation of affective touch.

% Mediated Touch and Vibrotactile Feedback for Emotional Communication
With advancements in haptic technology, researchers have begun exploring mediated touch, where tactile signals are transmitted through digital or robotic interfaces, as a means of conveying emotions \cite{olugbade2023touch}. Mediated touch systems enable remote affective communication, such as haptic telepresence, where one user’s touch is reproduced through a robotic or vibrotactile interface \cite{smith2007communicating}. Vibrotactile haptics can encode emotions through variations in frequency, amplitude, and rhythm, simulating natural touch-like sensations \cite{rantala2013touch}. Previous research has suggested that certain vibrotactile patterns can be associated with positive and negative emotions \cite{ju2021haptic}\cite{ren2025touched}. This is particularly relevant in robotic interaction, where direct human-like touch is not always possible, and vibrations can serve as an alternative means of emotional expression.

% Situational Context and the Interpretation of Affective Touch
Affective perception is not solely determined by the physical properties of haptic feedback; it is also shaped by situational cues and contextual meaning \cite{hoemann2017mixed}. In human-human interaction, the same physical touch can carry vastly different meanings depending on the context \cite{gallace2010science}. Moreover, more recent studies indicate that contextual and social factors significantly influence the emotional interpretation of touch \cite{van2015social}. For instance, a firm handshake in a business setting conveys professionalism and confidence, whereas the same touch in an intimate setting may feel cold and distant \cite{huwer2003understanding}. Similarly, research has shown that most touch behaviours carry symbolic meaning and can effectively communicate complex emotions \cite{jones1985naturalistic}. In HRI, similar principles apply; how people interpret a robot’s haptic feedback depends on the situational cues surrounding the interaction \cite{urakami2023nonverbal}. Multimodal signals, such as facial expressions, verbal utterances, and body language, significantly shape how people perceive touch-based robotic interactions \cite{tielman2014adaptive}. However, existing studies have not systematically examined the role of context in shaping the perception of robotic haptic feedback. 

To address this gap, the study investigates how situational context and tactile feedback interact to shape emotional interpretation during interactions with a humanoid robot (Pepper). The following research questions (RQs) guide the study:

\begin{enumerate}
    \item \textbf{RQ1}: To what extent can participants reliably decode emotional states from vibrotactile feedback delivered by Pepper through a wearable haptic device?

    \item \textbf{RQ2}: How does situational context shape the interpretation of {valence}, {arousal}, and {dominance} conveyed by haptic feedback, and to what extent does contextual information bias or override haptic cues across these affective dimensions?

    % \item \textbf{RQ3}: How does situational context influence the interpretation of the \emph{arousal} conveyed by a haptic stimulus, and does contextual information modulate perceived arousal?

    % \item \textbf{RQ4}: How does situational context affect the perceived \emph{dominance} expressed through haptic feedback, and does it alter participants’ judgments of the perceived dominance from the robot?

    \item \textbf{RQ3}: 
    % To what extent can affective judgments under combined visual and vibrotactile stimulation be predicted from unimodal video-based and vibrotactile affective responses, and does predictive performance differ across arousal, valence, and dominance?
    To what extent can affective judgements under combined visual and vibrotactile stimulation be predicted from unimodal video-only and haptics-only responses, and does predictive performance differ across arousal, valence, and dominance?
    
\end{enumerate}

This work extends our previous conference paper \cite{ren2025situated}, which established that situational context influences how people interpret affective robotic touch. Building on this finding, the present study examines how contextual and haptic information contribute differently to arousal, valence, and dominance, extending the original analysis to include dominance as an additional affective dimension. We further investigate these relationships through repeated-measures statistical analyses and computational modelling of combined affective judgements from unimodal perceptual responses. This work makes three contributions to human--robot interaction. First, we provide empirical evidence of dimension-specific relationships between situational context and vibrotactile feedback. Arousal consistently distinguished the two haptic patterns across contexts, valence exhibited context-dependent haptic differences, and dominance reflected contributions from both contextual and haptic information. Second, we advance a situated understanding of affective robotic touch by showing that emotional meanings associated with isolated tactile signals do not necessarily transfer to social interaction contexts. These findings highlight the need to consider the surrounding interaction and the affective dimension being communicated when designing and evaluating robotic haptic behaviours. Third, we introduce an input-conditioned multimodal prediction model that relates unimodal perceptual responses to combined affective judgements, providing a computational approach to investigating context sensitive affective integration in HRI.

\section{Related Work}

\subsection{Affective Touch and Mediated Haptic Communication}

Touch plays a central role in human emotional communication, supporting social bonding, affect regulation, and interpersonal understanding \cite{cascio2019social}. Through touch, people can communicate different affective and social intentions, including comfort, affection, reassurance, and distress. Unlike visual or auditory signals, tactile communication involves direct bodily sensation, and its meaning is shaped by both the physical characteristics of touch and the circumstances in which it occurs. In human--robot interaction (HRI), tactile interaction has been explored as a means of influencing users' emotional responses, attitudes, and behaviours \cite{ren2024tactile}, while also providing robots with an additional channel for affective communication.

Advances in haptic technologies have extended affective touch beyond direct physical contact to mediated social touch, where tactile sensations are transmitted or reproduced through technological interfaces. Huisman \cite{huisman2017social} reviewed technologies for mediated social touch, highlighting their potential to support affective communication between geographically separated individuals and between humans and artificial social agents. Such systems employ vibrotactile, pressure-based, and other forms of haptic feedback to reproduce aspects of social touch without requiring direct interpersonal contact. Vibrotactile feedback is particularly relevant because it can communicate tactile information through variations in intensity, frequency, spatial distribution, and temporal patterns \cite{choi2012vibrotactile}. Previous studies have investigated the relationship between these parameters and affective qualities, demonstrating the potential of vibration-based interfaces to convey distinguishable emotional cues \cite{ren2025touched,wang2025haptic}.

Mediated social touch has also been investigated in remote interpersonal communication. Erk et al.\ \cite{erk2015effects} examined mediated hand pressure during a remotely shared video-watching experience, investigating its effects on affective experience and interpersonal trust. Similarly, Chan et al.\ \cite{chan2021co} investigated co-verbal remote touch during video-mediated conversations, where participants exchanged tactile squeezes while discussing emotionally salient topics. Their findings demonstrated that remote touch could influence affective experiences and physiological responses, with the communicative intention of the touch playing an important role in its impact. These studies suggest that mediated touch can support emotional communication, but also that tactile signals are interpreted alongside other elements of the ongoing interaction.

In HRI, mediated haptic feedback provides opportunities for robots to communicate affective information when direct physical contact is impractical or unavailable. However, the ability to distinguish emotional qualities from vibration patterns alone does not necessarily establish how those signals will be interpreted within a social interaction. A tactile pattern associated with a particular emotion may acquire a different meaning when accompanied by visual information about the robot's situation or behaviour. This distinction between encoding affective information through haptic signals and interpreting those signals in context motivates further investigation of how affective haptic feedback is perceived alongside other modalities.

\subsection{Visual and Haptic Feedback in Mediated Interaction}

Visual information provides important cues for interpreting social interactions, including the actions of others, their non-verbal behaviour, and the circumstances surrounding an event. In mediated communication, video can provide access to these situational cues, while haptic feedback introduces an additional bodily channel. Combining visual and tactile information may therefore support richer affective communication, although the contribution of each modality can depend on the relationship between the cues and the social context in which they are presented.

Previous research has examined the combination of visual communication and mediated social touch. Yarosh et al.\ \cite{yarosh2022perceptions} compared video chat, visually mediated touch through a shared projected workspace, and a multimodal system combining this visual interaction with haptic feedback. Their study examined how technology modality, interpersonal relationships, and the emotional salience of a task influenced mediated social touch experiences. The findings indicated that visual representations of touch could support social communication and that adding physical haptic feedback did not consistently improve all evaluated outcomes. These observations suggest that the contribution of haptic feedback depends on the wider communicative situation rather than simply the presence of an additional sensory channel.

Other studies have investigated how tactile feedback operates alongside video communication. Chan et al.\ \cite{chan2021co} examined remote touch during video conversations, demonstrating that participants used tactile signals for different communicative purposes and that their affective consequences depended on how touch was used within the conversation. Similarly, research on mediated social touch has highlighted the importance of combining tactile information with visual, verbal, and other contextual cues rather than treating each channel independently \cite{erk2015effects}. These findings suggest that visual and haptic information can jointly contribute to affective communication, but their relationship is shaped by the social meaning of the interaction.

Visual information can also shape affective touch perception when the observer does not directly experience the observed contact. Willemse et al.\ \cite{willemse2016observing} investigated how participants evaluated stroking interactions presented through video, varying both the stroking velocity and the type of agent delivering the touch. Their findings indicated that perceived pleasantness depended on the physical characteristics of the observed touch as well as visual social cues associated with the touching agent. This illustrates how visual information can influence judgements about affective touch even in the absence of directly felt tactile stimulation.

Several studies have further explored affective communication through haptic interfaces and multimodal combinations \cite{akshita2015towards,rantala2013touch,ju2021haptic,smith2007communicating}. Together, this research demonstrates the potential of visual and haptic channels to support emotional communication. However, existing studies have often concentrated on communication effectiveness, social presence, pleasantness, or the recognition of particular emotional categories. Comparatively less attention has been given to how visual representations of specific social events shape the interpretation of vibrotactile affective feedback attributed to a robot, particularly when the visual situation and haptic signal suggest different emotional meanings.

The present study examines this relationship through prerecorded videos depicting different human--robot interaction situations and vibrotactile feedback presented through a wearable interface. Unlike live remote-touch communication studies, the aim is not to evaluate interpersonal communication across distance, but to investigate how situational information conveyed through video changes the interpretation of affective haptic feedback associated with a robot.

\subsection{Contextual Modulation of Affective Perception}

Affective meaning is understood to be context-sensitive and dynamically negotiated \cite{metallinou2012context}. Previous research has shown that sensory and behavioural signals can elicit different affective interpretations depending on framing, social intentions, and interaction history \cite{curran2019understanding,jensen2016affect}. These findings challenge the assumption that emotional meaning can be determined solely from isolated sensory signals and highlight the importance of considering the circumstances in which affective communication occurs.

A substantial body of research in psychology and social interaction has demonstrated that the emotional meaning of touch is strongly influenced by situational and social context \cite{suvilehto2023and}. The same physical contact may be perceived as comforting, neutral, or threatening depending on relational factors \cite{krahe2024meaning}, cultural norms \cite{sorokowska2021affective}, and the broader sensory and communicative environment. Research on touch perception and communication has also highlighted the relevance of sensory processing \cite{abraira2013sensory} and verbal communication \cite{shi2022touching} in understanding how touch is experienced and interpreted. Consequently, interpreting affective touch requires consideration of both the tactile stimulus and the social information available to the recipient.

Similar considerations arise in HRI. Contextual cues such as gaze behaviour, verbal utterances, and action semantics can influence how people interpret non-verbal robot behaviours \cite{urakami2023nonverbal}. Research on tactile affective communication has also explored how people make sense of touch in specific social circumstances. For example, Price et al.\ \cite{price2022making} investigated affective tactile communication through interviews, providing qualitative insights into the situated meanings attributed to touch. Such work highlights that the social interpretation of touch involves more than its physical characteristics and may depend on participants' expectations, experiences, and understanding of the interaction.

Research on mediated social touch provides further evidence for the role of context. Huisman \cite{huisman2017social} identified multimodal cues and contextual factors as important considerations in the design of social touch technologies. In video-mediated communication, Yarosh et al.\ \cite{yarosh2022perceptions} demonstrated that interpersonal relationships, task characteristics, and communication technologies influenced experiences of mediated touch. Together, these findings suggest that affective meaning cannot be attributed to a haptic signal independently of the social situation in which it is presented.

The interaction between sensory information and context is also relevant to the perception of affective dimensions. Existing research has examined social touch and affective perception from different psychological and technological perspectives \cite{gallace2010science,van2015social,akshita2015towards}. However, affective experience is not necessarily represented by a single positive--negative judgement. Dimensional approaches distinguish between valence, arousal, and dominance, capturing different aspects of emotional experience \cite{mehrabian1996pleasure,bradley1994measuring}. Valence concerns the pleasantness or unpleasantness associated with an experience, arousal concerns its activation or intensity, and dominance concerns perceived control or influence.

These dimensions may not depend equally on the same sources of information. For example, a visual representation of an interaction can provide information about the social implications of an action, whereas vibrotactile feedback can provide information about the intensity and temporal characteristics of an affective signal. This raises the possibility that contextual and tactile information contribute differently to judgements of valence, arousal, and dominance.

Our previous work, \textit{Situated Haptic Interaction: Exploring the Role of Context in Affective Perception of Robotic Touch} \cite{ren2025situated}, provided initial evidence that situational context can influence the interpretation of affective vibrotactile feedback attributed to a robot. Building on this work, the present study extends the analysis to dominance and examines the differential contributions of video-based situational information and tactile feedback across all three affective dimensions. Rather than assuming that context uniformly changes affective perception, we investigate whether different dimensions exhibit distinct patterns of contextual and haptic influence.

\subsection{Multimodal Affective Fusion and Prediction}

Multimodal affective computing seeks to understand and predict emotional states by combining information from different sensory, behavioural, and contextual sources. Traditional approaches include feature concatenation, regression-based models, kernel methods, and nonlinear architectures, while more recent approaches have explored a range of adaptive and representation-based fusion strategies \cite{baltruvsaitis2018multimodal,poria2017review}. Such methods have been widely investigated in affective computing, particularly for combining visual, auditory, and linguistic information \cite{akccay2020speech}.

An important consideration in multimodal integration is that different sources of information may contribute unequally to affective interpretation. The relative importance of a modality may vary with the emotional dimension being evaluated, the characteristics of the stimulus, and the available contextual information. Research on affective experiences and emotion concepts has emphasised the complexity of emotion representation and interpretation \cite{hoemann2017mixed}, while work on affective haptic communication suggests that tactile cues can be interpreted in relation to other sensory and contextual information \cite{akshita2015towards,smith2007communicating}. These observations motivate examining affective integration as a context-sensitive process rather than assuming that all modalities contribute equally.

Adaptive fusion methods offer a means of representing such variability. Mixture-of-experts models, for example, combine the outputs of specialised components using gating mechanisms that can adjust their relative contributions according to the input. These methods have been used in multimodal emotion recognition to account for differences in the information provided by individual modalities \cite{ramaswamy2024multimodal}. More broadly, mixture-of-experts architectures provide a flexible approach to learning input-dependent combinations of information sources, although the resulting weights should not automatically be interpreted as direct explanations of human perceptual processes.

Despite these methodological advances, predictive modelling of affective integration between situational visual context and vibrotactile feedback remains comparatively underexplored. In particular, there is a need to connect empirical evidence about context-dependent haptic interpretation with models that can predict combined affective judgements from responses to the individual modalities. Such an approach can help establish whether observed perceptual differences across affective dimensions can also be represented computationally.

% The present study addresses this problem by investigating how unimodal affective judgements relate to judgements formed under combined video and vibrotactile stimulation. Specifically, we examine whether the relative contributions of contextual and haptic information differ across arousal, valence, and dominance, and whether these differences can be captured through a dimension-specific multimodal prediction model. Using participants' video-only and haptics-only ratings as inputs, rather than raw video or vibration features, we evaluate the prediction of affective judgements under combined stimulation. In doing so, the study connects behavioural evidence of context-dependent affective touch perception with a computational account of multimodal affective integration.

\section{Methods}

This study explores how situational context influences the perception of haptic feedback in human-robot affective interactions. Specifically, the experiment examines how participants interpret emotions conveyed by a robot through vibratory feedback under six situational contexts.

\begin{figure*}[t]
\setlength{\abovecaptionskip}{0.2cm}   %表格和标题之间的距离
\setlength{\belowcaptionskip}{-0.1cm}  
\centering
\begin{subfigure}{0.28\textwidth}
    \centering
    \includegraphics[height=4.5cm]{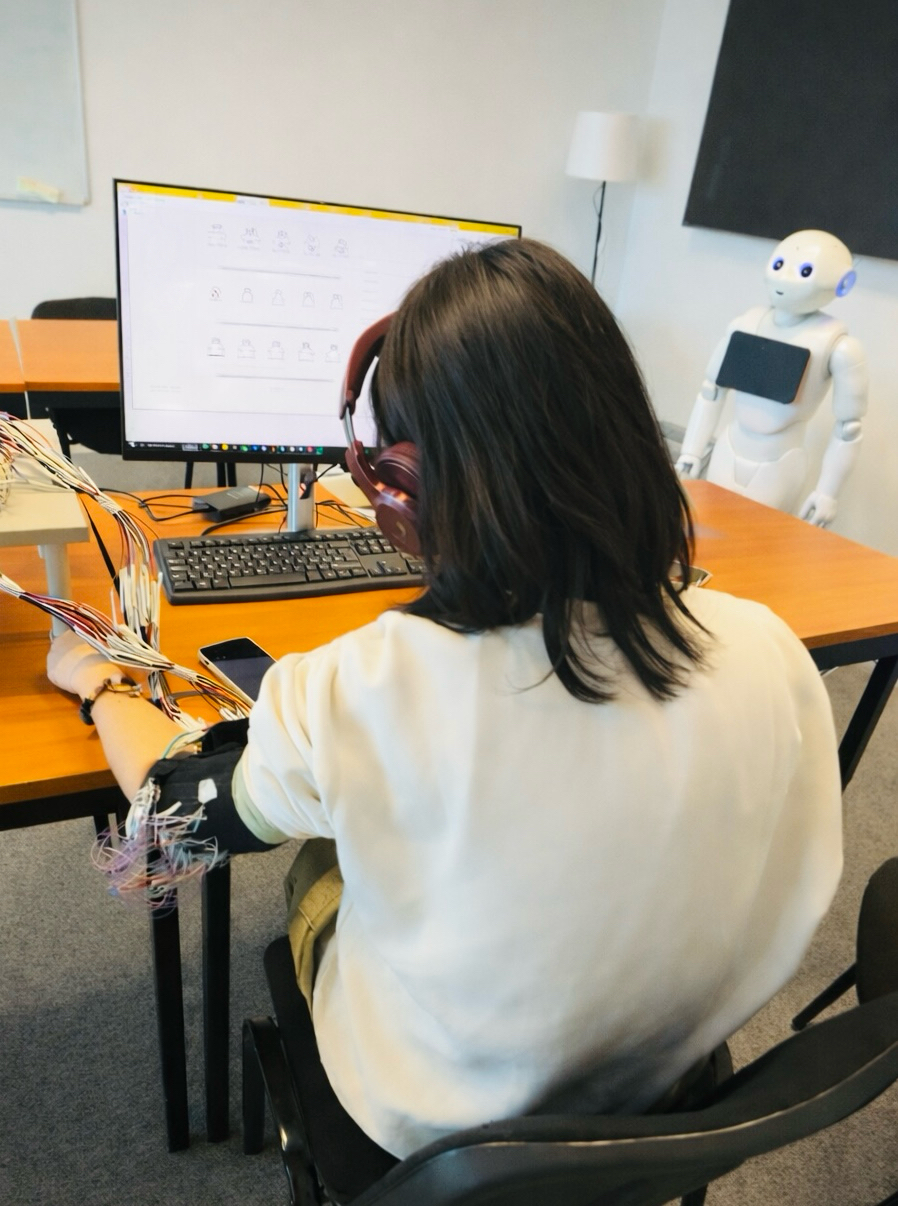}
\caption{Participants decode emotions.}
    \label{fig:interaction}
\end{subfigure}
\begin{subfigure}{0.38\textwidth}
    \centering
    \includegraphics[height=4.5cm]{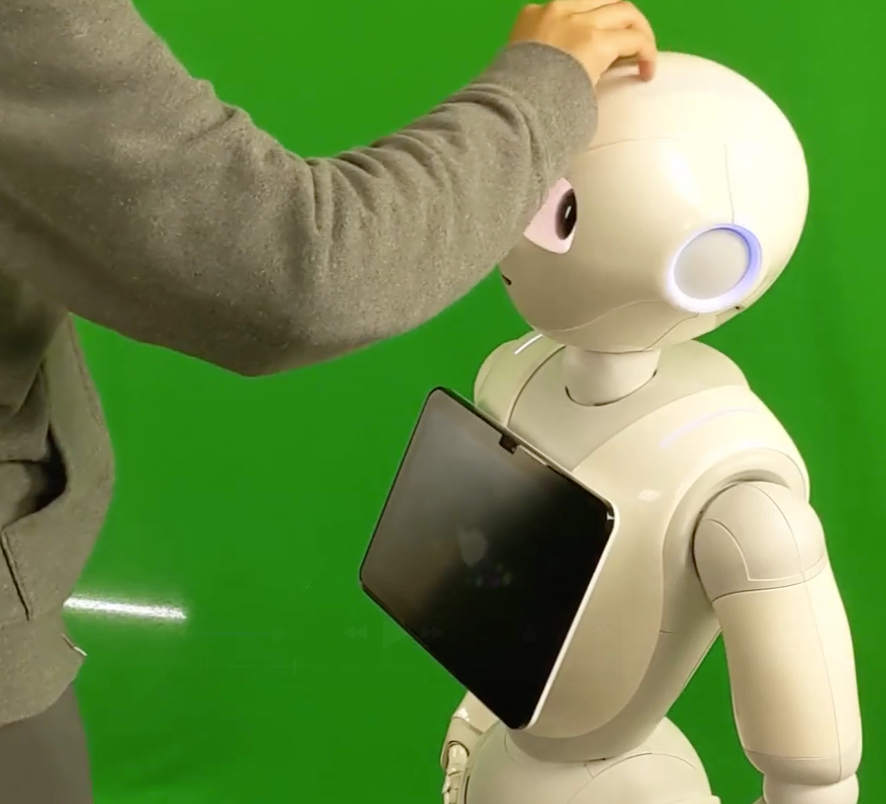}
\caption{Illustration of the ``Stroke'' video.}
    \label{fig:stoke}
\end{subfigure}
\begin{subfigure}{0.28\textwidth}
    \centering
    \includegraphics[height=4.5cm]{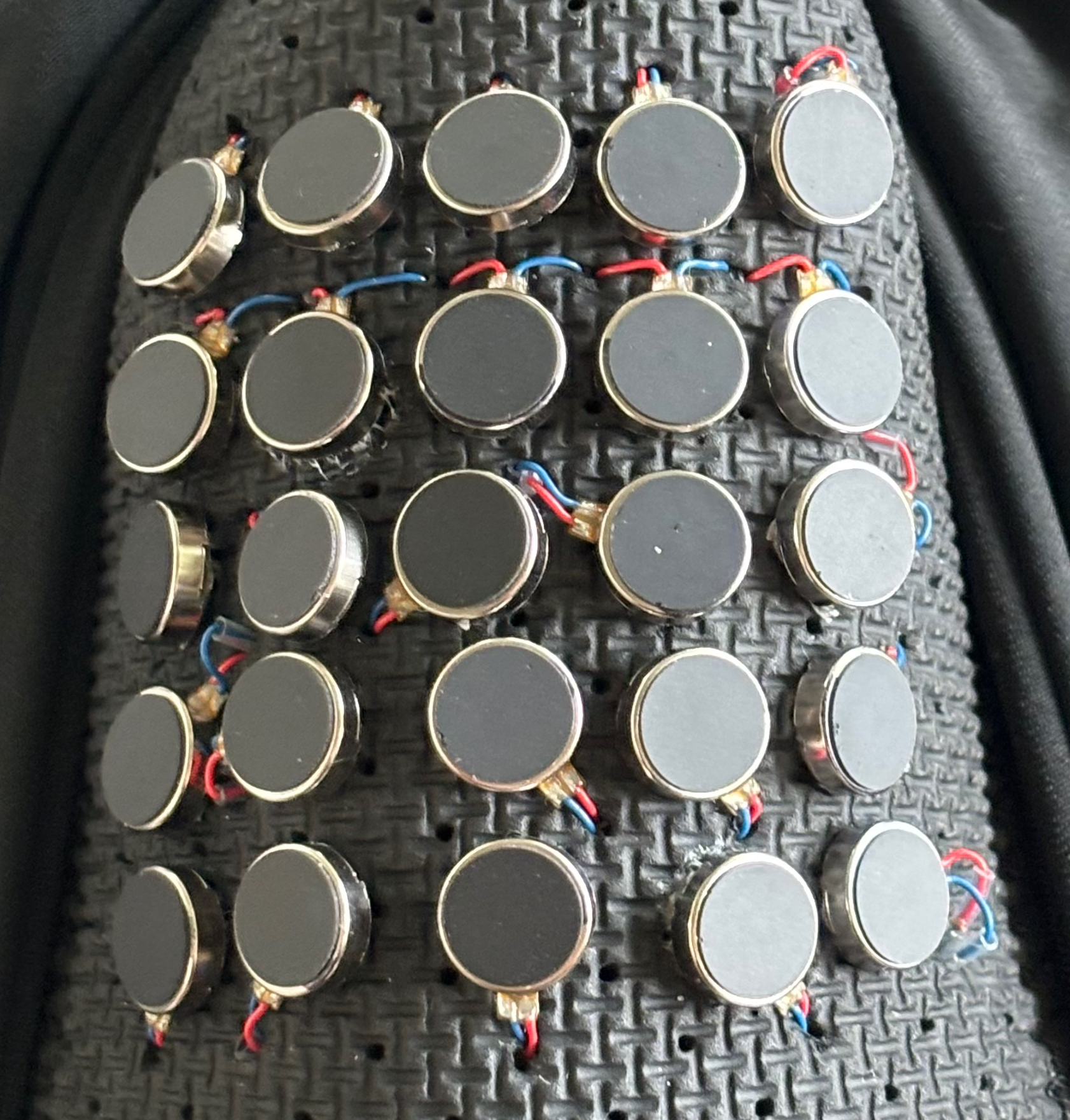}
    \caption{Distribution of vibration motors.}
    \label{fig:motors}
\end{subfigure}
\caption{Experiment setup and haptic interface illustration: (a) participants performing the emotion decoding task; (b) an example of a stroke video; (c) spatial arrangement of the vibration motors.}
\label{fig:experimentalsetup}
\end{figure*}

\subsection{Participants}

Thirty-two Chinese participants (17 female, 15 male; M = 27.6, SD = 3.2 years) participated in the experiment. Participants were recruited from a similar cultural background to ensure consistency in emotional interpretation. The study complied with ethical guidelines established by \emph{Ghent University}, and informed consent was obtained from all participants; they received 10 euros for compensation.

% 32 participants on a university campus, 17 identified as female, 15 as male, average age $27.5\pm 3.6$ years.

\subsection{Experimental design}

The experiment employed a within-subject design, in which each participant experienced all conditions, including: (1) two haptic feedback stimuli, namely a comfort stimulus with positive valence, low arousal, and low dominance, and an anger stimulus with negative valence, high arousal, and high dominance \cite{russell1980circumplex}; (2) six situational context videos (Kiss, Slap, Eye Contact, Stroke, Flick, and Cover Eyes), available on the project homepage \footnote{\url{https://github.com/qiaoqiao2323/Situational_haptic_interaction}}; and (3) the combination of each video with both haptic stimuli. In the combined conditions, participants first viewed a contextual video and then received the corresponding vibrotactile stimulus, after which they rated the robot's perceived affective state. Participants were asked to decode the emotions conveyed by the Pepper robot, which was present in the experiment room, through a vibration sleeve \cite{ren2025touched}, as shown in Fig.~\ref{fig:motors}.

\subsection{Haptic data construction}

We conducted data collection experiments to collect touch data associated with emotions through a $5 \times 5$ piezoresistive tactile sensor, as described in \cite{ren2024conveying}. Participants first expressed ten different emotions by touching the Pepper robot's upper arm, resulting in a dataset of 84 tactile files in CSV format at 45 Hz, each 10 seconds in duration.

To analyse this data, for each emotion, we applied the k-means clustering algorithm, grouping the audio features and tactile features in \cite{ren2024conveying} into three clusters based on their acoustic features. We identified the most populated cluster, representing the largest grouping of participants, as the most characteristic. Within this cluster, we calculated the Euclidean distance of each participant's expression features to the cluster centroid (average feature values) to assess each clip's representativeness. The three participants' IDs with the smallest distances to the centroid were selected as the most representative, and we chose one participant's data among the three to serve as a representative stimulus for all participants. In this experiment, we selected two haptic stimuli based on participant expressions: one representing ``anger'', characterized by high arousal and negative valence, and the other representing ``comfort'', characterized by low arousal and positive valence.

Then we translate the tactile files to vibrations, and the system uses pulse-width modulation (PWM) for precise control over the intensity of each motor’s vibration, which allows for modulation of the vibration intensity by rapidly switching the transistors on and off at varying duty cycles. Each vibration stimulus lasts for 10 seconds as well.

% By adjusting the duty cycle of the PWM signal, the perceived intensity of each motor’s vibration can be finely controlled, allowing the replicating of tactile dynamic patterns and converting them to vibration patterns.

% \subsection{Situational context actions construction}
\subsection{Situational context construction}

Inspired by \cite{read2014situational}, six situational interaction conditions were designed: Kiss, where the Pepper robot received a kiss from the human; Slap, where the human slapped Pepper’s face; Eye Contact, where Pepper made eye contact by looking at the camera; Stroke, where the human gently stroked Pepper’s head; Flick, where the human flicked Pepper’s forehead; and Cover Eyes, where the human covered Pepper’s eyes.
% Inspired by \cite{read2014situational}, six situational interaction conditions were designed: Kiss, in which a human kissed Pepper; Slap, in which a human slapped Pepper’s face; Eye Contact, in which Pepper looked toward the camera to establish eye contact; Stroke, in which a human gently stroked Pepper’s head; Flick, in which a human flicked Pepper’s forehead; and Cover Eyes, in which a human covered Pepper’s eyes.

\begin{figure}[h]
\setlength{\abovecaptionskip}{-0.3cm}   %表格和标题之间的距离
\setlength{\belowcaptionskip}{-0.1cm}  
\centering
\includegraphics[width=0.8\linewidth]{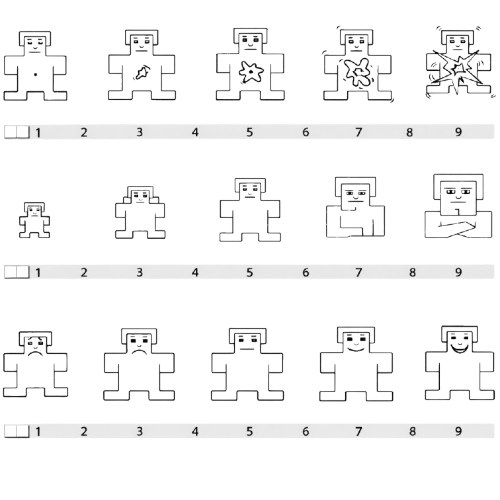}
\caption{Self Assessment Manikins (SAM) scales for valence, arousal, and dominance. The first row shows arousal, the second shows dominance, and the third shows valence.}
% AUTHOR CHECK: verify the source/permission and row order of the existing SAM.png; the scale citation in Procedures does not establish image provenance.
\label{fig::sam}
\end{figure}
    
\subsection{Procedures}

Each participant completed a threshold-perception pre-session and three rating phases. During the rating phases, participants rated the robot's perceived affect using the Self-Assessment Manikin (SAM) scales \cite{bradley1994measuring}, shown in Fig.~\ref{fig::sam}. For each emotional dimension (arousal, valence, and dominance), participants viewed a horizontal scale aligned with the five standard SAM pictorial anchors. A movable cursor was initially positioned at the center of the scale. Using a mouse operated with their right hand, participants adjusted the cursor to indicate the robot's perceived emotional state. The recorded ratings were integers from 1 to 9, with 1 corresponding to the leftmost SAM figure and 9 to the rightmost figure. The analysis uses these recorded discrete ratings; cursor movement does not imply that continuous-valued ratings were retained. Participants were not time-limited when providing their ratings. The order of the three rating phases (tactile-only, context-only, and combined tactile and context evaluation) was randomised, as was the order of stimulus presentation within each rating phase.

\begin{enumerate}
    \item \textbf{Pre-session (Threshold Perception)}: It served to ensure that all participants could perceive the vibrations.

    \item \textbf{Tactile-only Evaluation}: In this phase, the robot delivered an anger stimulus (\textbf{C\textsubscript{Tactile\textsuperscript{Anger}}}) and comfort stimulus (\textbf{C\textsubscript{Tactile\textsuperscript{Comfort}}}), and participants then rated the arousal, valence, and dominance of each stimulus.

    \item \textbf{Context-only Evaluation}: Participants rated affective states, including arousal, valence, and dominance, based solely on observing video scenarios (C\textsubscript{Context}). In this phase, participants viewed the robot experiencing an action from a human (e.g., being kissed or slapped) without receiving tactile feedback. 
    % Specifically, including \textbf{C\textsubscript{Kiss}}, \textbf{C\textsubscript{Slap}}, \textbf{C\textsubscript{Eye Contact}}, \textbf{C\textsubscript{Stroke}}, \textbf{C\textsubscript{Flick}}, \textbf{C\textsubscript{Cover eyes}}.
    The context conditions included \textbf{C\textsubscript{Kiss}}, \textbf{C\textsubscript{Slap}}, \textbf{C\textsubscript{Eye Contact}}, \textbf{C\textsubscript{Stroke}}, \textbf{C\textsubscript{Flick}}, and \textbf{C\textsubscript{Cover Eyes}}.

    \item \textbf{Combined Tactile and Context Evaluation}: Participants first observed a robot interaction scenario and then received either an ``Anger'' vibration (\textbf{C\textsubscript{Context\textsuperscript{Anger}}}) or a ``Comfort'' vibration (\textbf{C\textsubscript{Context\textsuperscript{Comfort}}}), after which they rated arousal, valence, and dominance. The contextual conditions included \textbf{C\textsubscript{Kiss}}, \textbf{C\textsubscript{Slap}}, \textbf{C\textsubscript{Eye Contact}}, \textbf{C\textsubscript{Stroke}}, \textbf{C\textsubscript{Flick}}, and \textbf{C\textsubscript{Cover Eyes}}.

\end{enumerate}

\subsection{Statistical analysis}

Non-parametric analyses were conducted using two-sided Wilcoxon signed-rank tests for paired comparisons and Friedman tests for repeated-measures comparisons across experimental conditions. Bonferroni corrections were applied to account for multiple comparisons within the relevant test families. Linear mixed-effects models were fitted to examine the effects of haptic condition, situational context, and their interaction on affective ratings, while accounting for individual differences through participant-level random effects. Models included comparisons between video-only and combined haptic–video conditions, as well as between the two haptic patterns. Fixed effects were evaluated using Type III tests with Satterthwaite approximations, and post-hoc marginal contrasts were adjusted for multiple comparisons. Additional random-effects structures were examined to assess the robustness of the findings. To account for the ordinal nature of the rating scales, cumulative-logit mixed models were also fitted as sensitivity analyses.

\section{Results and analysis}

\begin{figure*}
\setlength{\abovecaptionskip}{0cm}   
\setlength{\belowcaptionskip}{-0.1cm}  
\centering
\includegraphics[width=\linewidth]{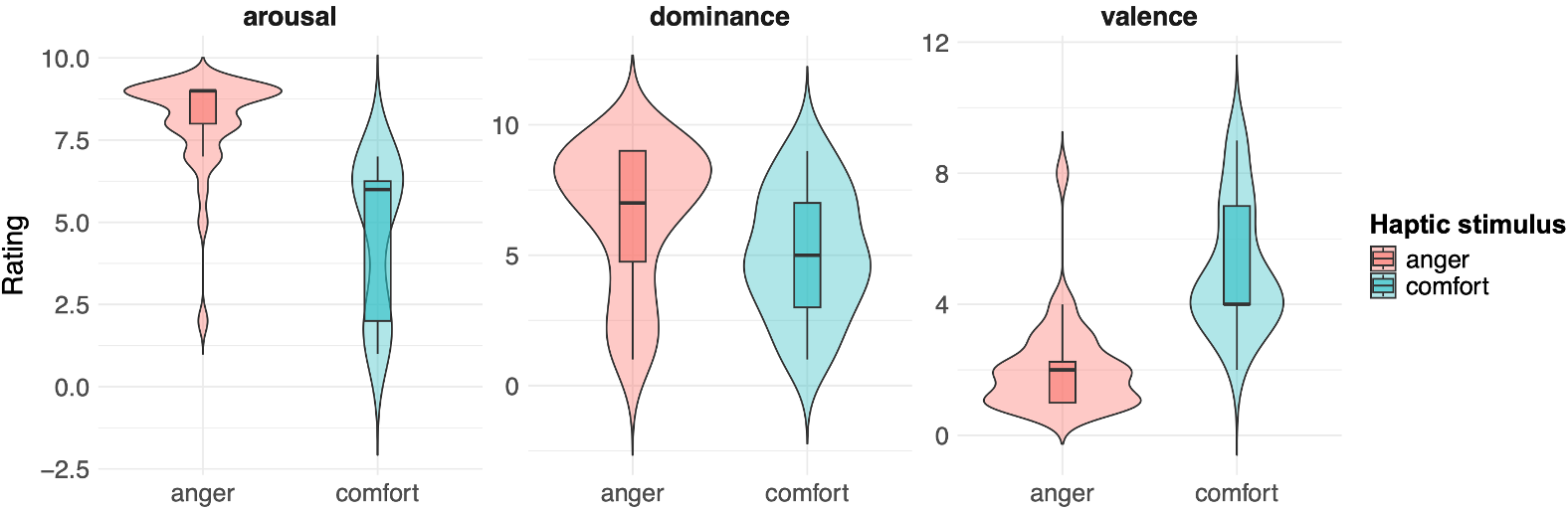}
\caption{Arousal, valence, and dominance ratings for the haptic stimuli. Red bars show the ``Anger'' stimulus, and blue bars show the ``Comfort'' stimulus. Paired comparisons remained significant for arousal and valence after correction across the three dimensions; the dominance comparison did not survive this correction.}
    \label{fig:touch_vad}
\end{figure*}

% Participants' valence and arousal ratings for emotions conveyed through tactile stimuli and visual situational contexts were analyzed using Kruskal-Wallis tests due to violations of normality assumptions assessed using the Shapiro-Wilk test. Post-hoc pairwise comparisons were conducted using Wilcoxon signed-rank tests with Bonferroni correction.

% \begin{figure*}
% \centering
% \begin{subfigure}{0.45\textwidth}
%     \centering
%     \includegraphics[height=5cm]{img/Arousal.pdf}
% \caption{Arousal.}
%     \label{fig:arousal}
% \end{subfigure}
% \begin{subfigure}{0.45\textwidth}
%     \centering
%     \includegraphics[height=5cm]{img/Valence.pdf}
%     \caption{Participant interacting with Pepper.}
%     \label{fig:valence}
% \end{subfigure}
% \caption{Arousal and valence comparison between action only and touch only.}
% \label{fig:touch}
% \end{figure*}

\begin{table*}[t] % \footnotesize
\setlength{\abovecaptionskip}{0.1cm}   % 表格和标题之间的距离 
\setlength{\belowcaptionskip}{-0cm}  
\renewcommand\tabcolsep{3.0pt} % 调整表格的列间距
\centering
\caption{Arousal scores for situational context affective tactile interaction.}
\begin{tabular}{
p{2.8cm}<{\centering}  
p{1.8cm}<{\centering} p{1.8cm}<{\centering}  
p{1.8cm}<{\centering} p{1.8cm}<{\centering}  
p{1.8cm}<{\centering} p{1.8cm}<{\centering}  
}
\hline
{Haptic Stimulus} & Eye Contact & Cover Eyes & Flick & Kiss & Slap & Stroke \\
\hline
No haptic feedback & $3.25\pm1.81$ & $6.25\pm2.03$ & $5.75\pm1.98$ & $5.84\pm2.49$ & $7.81\pm1.45$ & $3.78\pm2.39$ \\
Anger ($8.06\pm1.50$) & $7.09\pm1.99$ & $8.12\pm1.24$ & $7.81\pm1.33$ & $8.25\pm1.19$ & $8.28\pm1.28$ & $7.28\pm1.85$ \\
Comfort ($4.66\pm2.28$) & $4.16\pm1.71$ & $5.41\pm1.72$ & $4.84\pm1.82$ & $5.19\pm2.10$ & $5.75\pm2.06$ & $4.94\pm1.81$ \\
\hline
\end{tabular}
\label{tab:arousal}
\end{table*}

\begin{table*}[t] % \footnotesize
\setlength{\abovecaptionskip}{0.1cm}   % 表格和标题之间的距离 
\setlength{\belowcaptionskip}{-0cm}  
\renewcommand\tabcolsep{3.0pt} % 调整表格的列间距
\centering
\caption{Valence scores for situational context affective tactile interaction.}
\begin{tabular}{
p{2.8cm}<{\centering}  
p{1.8cm}<{\centering} p{1.8cm}<{\centering}  
p{1.8cm}<{\centering} p{1.8cm}<{\centering}  
p{1.8cm}<{\centering} p{1.8cm}<{\centering}  
}
\hline
{Haptic Stimulus} & Eye Contact & Cover Eyes & Flick & Kiss & Slap & Stroke \\
\hline
No haptic feedback & $5.62\pm1.29$ & $3.25\pm1.67$ & $3.28\pm1.40$ & $8.12\pm0.91$ & $1.72\pm1.05$ & $6.78\pm1.31$ \\
Anger ($2.06\pm1.41$) & $5.28\pm2.30$ & $2.72\pm1.76$ & $2.97\pm1.64$ & $7.94\pm1.70$ & $1.50\pm0.72$ & $7.38\pm1.54$ \\
Comfort ($5.09\pm1.92$) & $5.16\pm1.35$ & $3.94\pm1.72$ & $3.69\pm1.31$ & $6.44\pm1.32$ & $2.38\pm1.01$ & $6.25\pm1.52$ \\

\hline
\end{tabular}
\label{tab:valence}
\end{table*}

\begin{table*}[t] % \footnotesize
\setlength{\abovecaptionskip}{0.1cm}   % 表格和标题之间的距离 
\setlength{\belowcaptionskip}{-0cm}  
\renewcommand\tabcolsep{3.0pt} % 调整表格的列间距
\centering
\caption{Dominance scores for situational context affective tactile interaction.}
\begin{tabular}{
p{2.8cm}<{\centering}  
p{1.8cm}<{\centering} p{1.8cm}<{\centering}  
p{1.8cm}<{\centering} p{1.8cm}<{\centering}  
p{1.8cm}<{\centering} p{1.8cm}<{\centering}  
}
\hline
{Haptic Stimulus} & Eye Contact & Cover Eyes & Flick & Kiss & Slap & Stroke \\
\hline
No haptic feedback & $5.16\pm2.17$ & $4.19\pm2.79$ & $4.91\pm2.13$ & $7.09\pm1.80$ & $4.44\pm3.11$ & $5.75\pm2.08$ \\
Anger ($6.56\pm2.71$) & $5.22\pm2.47$ & $4.59\pm3.07$ & $5.47\pm2.63$ & $7.72\pm1.75$ & $5.09\pm3.31$ & $7.00\pm1.78$ \\
Comfort ($5.03\pm2.39$) & $5.19\pm1.65$ & $4.22\pm2.15$ & $4.19\pm1.60$ & $5.91\pm1.61$ & $3.34\pm2.06$ & $6.00\pm1.65$ \\

\hline
\end{tabular}
\label{tab:dominance}
\end{table*}

\subsection{Tactile stimulus only}

A paired Wilcoxon signed-rank test indicated significant differences between C\textsubscript{Tactile\textsuperscript{Anger}} ($8.06\pm1.50$) and C\textsubscript{Tactile\textsuperscript{Comfort}} ($4.66\pm2.28$) haptic stimuli for arousal ratings ($V=498.5$, $p_{\mathrm{adj}}<.001$, rank-biserial $r=.89$). Similarly, valence ratings significantly differed between C\textsubscript{Tactile\textsuperscript{Anger}} ($2.06\pm1.41$) and C\textsubscript{Tactile\textsuperscript{Comfort}} ($5.09\pm1.92$; $V=20$, $p_{\mathrm{adj}}<.001$, $r=-.91$). In addition, the dominance rating for C\textsubscript{Tactile\textsuperscript{Anger}} ($6.56\pm2.71$) was descriptively higher than for C\textsubscript{Tactile\textsuperscript{Comfort}} ($5.03\pm2.39$), but the difference did not survive Bonferroni correction across the three dimensions ($V=359$, unadjusted $p=.029$, $p_{\mathrm{adj}}=.088$, $r=.45$). The results are shown in Fig.~\ref{fig:touch_vad} and Tables~\ref{tab:arousal}--\ref{tab:dominance}. These comparisons indicate that the two stimuli differed in perceived arousal and valence. Mean paired differences (anger minus comfort) were 3.41 points (95\% participant-bootstrap CI [2.41, 4.34]) for arousal and $-3.03$ points (95\% CI [$-3.88$, $-2.16$]) for valence.

\subsection{Action videos}
\subsubsection{Arousal analysis}

The results are shown in Table~\ref{tab:arousal}. A Friedman test with participant as the blocking factor revealed a significant effect of situational context on arousal ($\chi^2(5)=65.44$, Kendall's $W=.409$, $p<.001$). Post-hoc Wilcoxon signed-rank tests with Bonferroni correction over 15 pairs further explored these differences. For arousal ratings, significant differences emerged between \textbf{C\textsubscript{Stroke}} and \textbf{C\textsubscript{Flick}} ($p=0.0469$); \textbf{C\textsubscript{Stroke}} and \textbf{C\textsubscript{Kiss}} ($p=0.0046$); \textbf{C\textsubscript{Stroke}} and \textbf{C\textsubscript{Cover Eyes}} ($p=0.0029$); \textbf{C\textsubscript{Stroke}} and \textbf{C\textsubscript{Slap}} ($p<.001$); \textbf{C\textsubscript{Flick}} and \textbf{C\textsubscript{Slap}} ($p<.001$); \textbf{C\textsubscript{Flick}} and \textbf{C\textsubscript{Eye Contact}} ($p<.001$); \textbf{C\textsubscript{Kiss}} and \textbf{C\textsubscript{Slap}} ($p=0.0041$); \textbf{C\textsubscript{Kiss}} and \textbf{C\textsubscript{Eye Contact}} ($p<.001$); \textbf{C\textsubscript{Cover Eyes}} and \textbf{C\textsubscript{Slap}} ($p=0.0099$); \textbf{C\textsubscript{Cover Eyes}} and \textbf{C\textsubscript{Eye Contact}} ($p<.001$); \textbf{C\textsubscript{Slap}} and \textbf{C\textsubscript{Eye Contact}} ($p<.001$). No significant differences were found between \textbf{C\textsubscript{Stroke}} and \textbf{C\textsubscript{Eye Contact}}; \textbf{C\textsubscript{Flick}} and \textbf{C\textsubscript{Kiss}}; \textbf{C\textsubscript{Flick}} and \textbf{C\textsubscript{Cover Eyes}}; \textbf{C\textsubscript{Kiss}} and \textbf{C\textsubscript{Cover Eyes}}. These results indicate variation in arousal ratings across situational contexts.

\begin{figure*}
\centering
\begin{subfigure}{\textwidth}
    \centering
    \includegraphics[width=\linewidth]{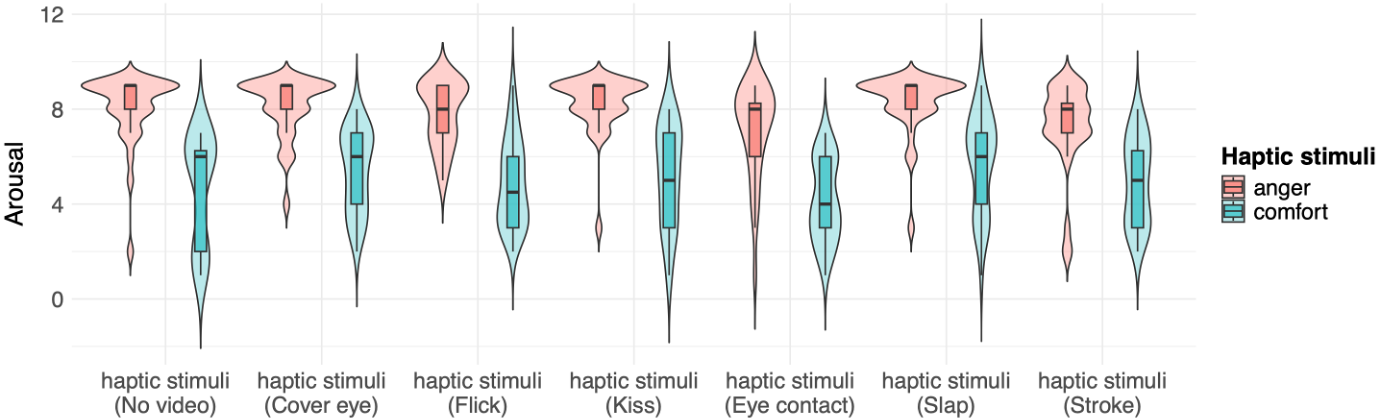}
\caption{Comparison of arousal ratings between the haptics-only and video–haptics conditions. Blue bars denote the ``Comfort'' stimulus, and red bars denote the ``Anger'' stimulus. Arousal ratings were primarily driven by the haptic stimulus.}
    \label{fig:touch_arousal}
\end{subfigure}
\begin{subfigure}{\textwidth}
    \centering
    \includegraphics[width=\linewidth]{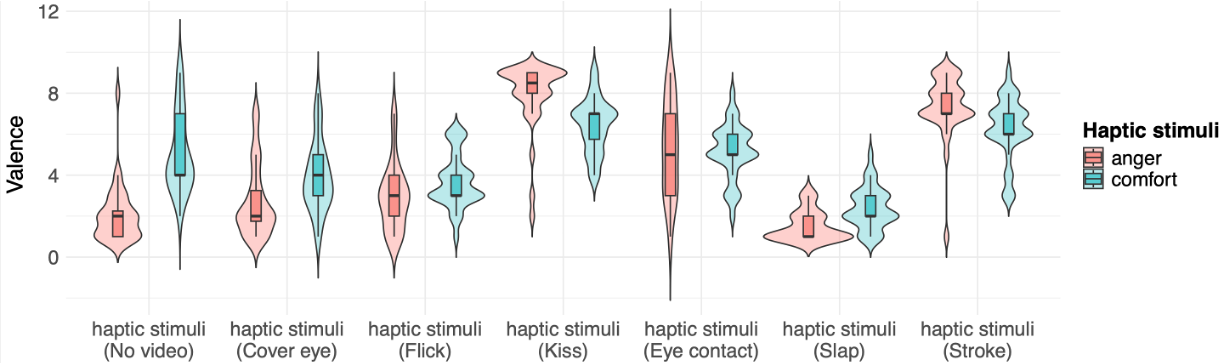}
    \caption{Valence comparison between the tactile feedback and video with tactile feedback: blue bars represent the ``Comfort'' stimulus, and red bars represent the ``Anger'' stimulus. }
    \label{fig:touch_valence}
\end{subfigure}
\begin{subfigure}{\textwidth}
    \centering
    \includegraphics[width=\linewidth]{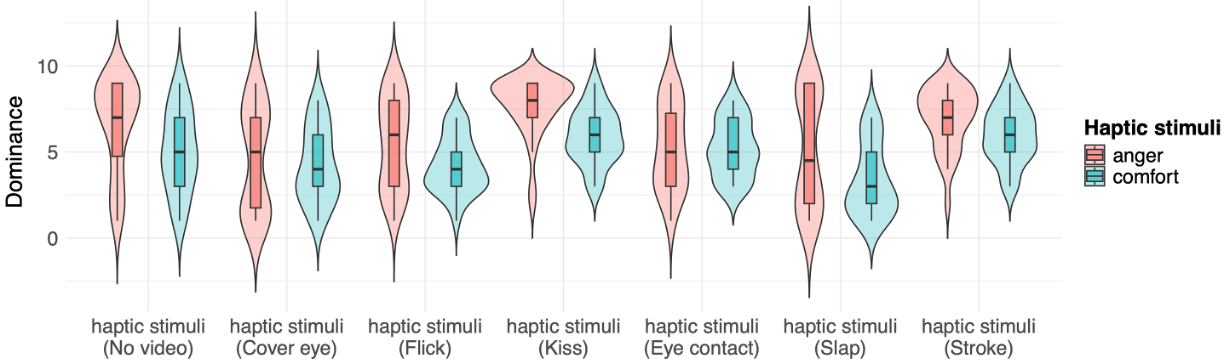}
    \caption{For the dominance comparison between the tactile feedback and video with tactile feedback, blue bars represent the ``Comfort'' stimulus, and red bars represent the ``Anger'' stimulus. }
    \label{fig:touch_dominance}
\end{subfigure}
\caption{Comparison of the haptics-only and video-haptics conditions. (a) Arousal ratings were primarily driven by the haptic stimulus, with limited modulation from situational context. 
(b) Valence ratings differed across situational
contexts for both haptic patterns, illustrating
context-dependent interpretations of the same
vibrotactile stimuli.}
\label{fig:touch}
\end{figure*}

\subsubsection{Valence analysis}

A Friedman test revealed differences across situational contexts in valence ratings ($\chi^2(5)=134.32$, Kendall's $W=.840$, nine-test-adjusted $p<.001$). Post-hoc paired comparisons with Bonferroni correction further examined differences across the six contexts. All context pairs except Flick versus Cover Eyes differed after correction over 15 paired comparisons, indicating that participants' valence responses varied substantially across situational contexts.

\subsection{Dominance analysis}

\begin{figure*}
\centering
\begin{subfigure}{\textwidth}
    \centering
    \includegraphics[width=\linewidth]{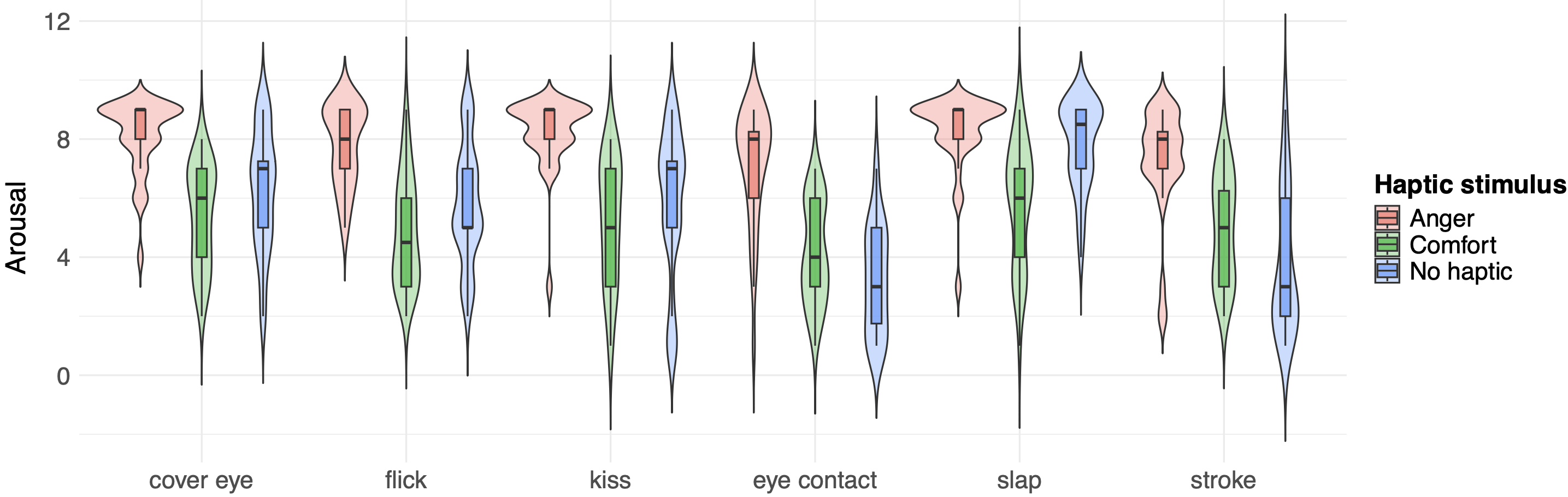}
\caption{For the arousal comparison between the video-only and video with tactile feedback conditions, green bars show the “Comfort” stimulus, red bars show the “Anger” stimulus, and blue bars show the situational context in the video-only condition without haptic stimulation.}
    \label{fig:video_arousal}
\end{subfigure}
\begin{subfigure}{\textwidth}
    \centering
    \includegraphics[width=\linewidth]{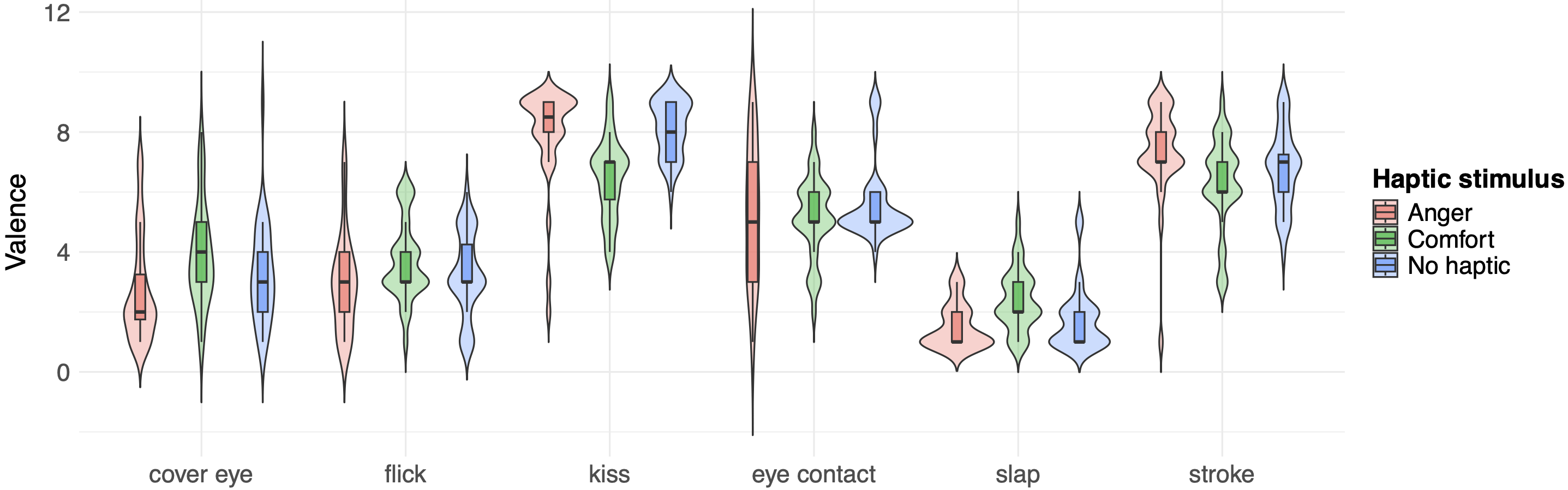}
    \caption{Valence comparison between the video only and video with tactile feedback, green bars represent the ``Comfort'' stimulus, red bars represent the ``Anger'' stimulus, and blue bars represent the situational context video only, which is without haptic stimulus.}
    \label{fig:video_valence}
\end{subfigure}
\begin{subfigure}{\textwidth}
    \centering
    \includegraphics[width=\linewidth]{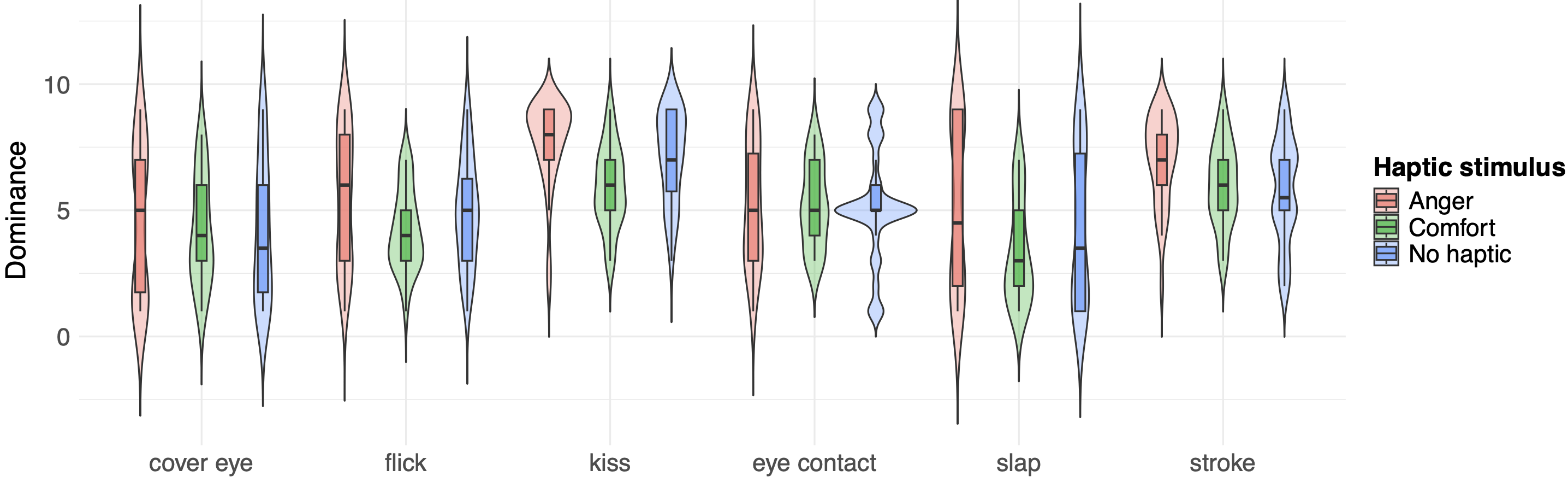}
    \caption{For the dominance comparison between the video only and video with tactile feedback, green bars represent the ``Comfort'' stimulus, red bars represent the ``Anger'' stimulus, and blue bars mean situational context video only, which is without haptic stimulus.}
    \label{fig:video_dominance}
\end{subfigure}
\caption{Comparison between the video-only and video–haptics conditions. (a) A significant difference in arousal ratings was observed between the video-only and video–haptics conditions. (b) Valence ratings were primarily determined by situational context, with limited influence from haptic input.}
\label{fig:video}
\end{figure*}

As shown in Fig.~\ref{fig:video_dominance} and Table~\ref{tab:dominance}, a Friedman test revealed differences across situational contexts in dominance ratings ($\chi^2(5)=26.84$, Kendall's $W=.168$, nine-test-adjusted $p<.001$). To further examine differences in perceived dominance across contexts, post-hoc paired comparisons with Bonferroni correction were conducted. In particular, the \textbf{C\textsubscript{Kiss}} condition had higher ratings than each of the other five contexts after correction over 15 paired comparisons (all adjusted $p<.024$); no other pairs reached significance. Overall, these findings suggest that perceived dominance was modulated by situational context, with the \emph{kiss} scenario standing out relative to other interactions.

% \vspace{-10em}  % 或者 -0.5em，根据你想要的紧凑程度调整

\subsection{Comparison between Haptic-Only and Video with Haptic Feedback}

\subsubsection{Arousal analysis}

Arousal ratings were analyzed for conditions combining action videos with haptic feedback and for haptics-only conditions; the haptics-only conditions served as the no situational context group. As shown in Fig.~\ref{fig:touch_arousal}, Friedman tests compared six action-video-with-haptics conditions and one haptics-only condition for each pattern. A significant difference was found for C\textsubscript{Tactile\textsuperscript{Anger}} ($\chi^2(6)=26.17$, Kendall's $W=.136$, $p_{\mathrm{adj}}=.002$). For C\textsubscript{Tactile\textsuperscript{Comfort}}, the difference did not survive correction across the nine Friedman tests ($\chi^2(6)=16.58$, $W=.086$, $p_{\mathrm{adj}}=.099$).

Post-hoc Wilcoxon signed-rank tests with Bonferroni correction over 21 pairs revealed no significant differences between C\textsubscript{Tactile\textsuperscript{Comfort}} and the six C\textsubscript{Context\textsuperscript{Comfort}} conditions. Similarly, no significant differences were found between C\textsubscript{Tactile\textsuperscript{Anger}} and the six C\textsubscript{Context\textsuperscript{Anger}} conditions. Significant differences were observed between C\textsubscript{Eye Contact\textsuperscript{Anger}} and C\textsubscript{Cover Eyes\textsuperscript{Anger}} ($p=0.009$), C\textsubscript{Eye Contact\textsuperscript{Anger}} and C\textsubscript{Kiss\textsuperscript{Anger}} ($p=0.011$), and C\textsubscript{Stroke\textsuperscript{Anger}} and C\textsubscript{Kiss\textsuperscript{Anger}} ($p=0.015$). For comfort, a significant difference was observed only between C\textsubscript{Eye Contact\textsuperscript{Comfort}} and C\textsubscript{Cover Eyes\textsuperscript{Comfort}} ($p=0.024$).

The results in Table~\ref{tab:arousal} show descriptively reduced variation in context mean arousal ratings with haptic feedback. Across all six video contexts, C\textsubscript{Context\textsuperscript{Anger}} differed from C\textsubscript{Context\textsuperscript{Comfort}} after correction over the 18 within-context modality comparisons. These findings indicate different perceived arousal for the two patterns; nonsignificant haptics-only versus combined comparisons do not establish that haptics override context.

\subsubsection{Valence analysis}

For valence, the results can be seen in Fig.~\ref{fig:touch_valence} and Table~\ref{tab:valence}. Friedman tests identified significant differences across the six video-with-haptics conditions and the haptics-only condition for both C\textsubscript{Tactile\textsuperscript{Anger}} ($\chi^2(6)=138.61$, Kendall's $W=.722$, $p_{\mathrm{adj}}<.001$) and C\textsubscript{Tactile\textsuperscript{Comfort}} ($\chi^2(6)=109.06$, $W=.568$, $p_{\mathrm{adj}}<.001$), with correction across the nine omnibus tests. Post-hoc Wilcoxon signed-rank tests with Bonferroni correction over 21 pairs revealed significant differences between C\textsubscript{Tactile\textsuperscript{Comfort}} and C\textsubscript{Flick\textsuperscript{Comfort}} ($p=0.020$), and between C\textsubscript{Tactile\textsuperscript{Comfort}} and C\textsubscript{Slap\textsuperscript{Comfort}} ($p<.001$). No other haptics-only versus combined comparison for comfort survived correction. Similarly, C\textsubscript{Tactile\textsuperscript{Anger}} differed from C\textsubscript{Eye Contact\textsuperscript{Anger}}, C\textsubscript{Kiss\textsuperscript{Anger}}, and C\textsubscript{Stroke\textsuperscript{Anger}} (all adjusted $p<.001$). Among the six video-containing conditions, 13 of 15 anger comparisons survived the 21-pair correction; the exceptions were C\textsubscript{Stroke\textsuperscript{Anger}} versus C\textsubscript{Kiss\textsuperscript{Anger}}, and C\textsubscript{Cover Eyes\textsuperscript{Anger}} versus C\textsubscript{Flick\textsuperscript{Anger}}. For comfort, 12 of 15 video-context comparisons survived correction; the exceptions were C\textsubscript{Stroke\textsuperscript{Comfort}} versus C\textsubscript{Kiss\textsuperscript{Comfort}}, C\textsubscript{Eye Contact\textsuperscript{Comfort}} versus C\textsubscript{Cover Eyes\textsuperscript{Comfort}}, and C\textsubscript{Cover Eyes\textsuperscript{Comfort}} versus C\textsubscript{Flick\textsuperscript{Comfort}}. These findings indicate that valence associated with the two haptic patterns varied with situational context.

\subsubsection{Dominance analysis}

As shown in Fig.~\ref{fig:touch_dominance} and Table~\ref{tab:dominance}, Friedman tests identified significant differences across the six video-with-haptics conditions and the haptics-only condition for both C\textsubscript{Tactile\textsuperscript{Anger}} ($\chi^2(6)=33.25$, Kendall's $W=.173$, $p_{\mathrm{adj}}<.001$) and C\textsubscript{Tactile\textsuperscript{Comfort}} ($\chi^2(6)=32.00$, $W=.167$, $p_{\mathrm{adj}}<.001$). Post-hoc pairwise comparisons used Wilcoxon signed-rank tests with Bonferroni correction over 21 pairs.

For both patterns, no significant differences were observed between the haptics-only condition and any corresponding combined condition (all adjusted $p\geq.05$). For comfort, significant differences were found between C\textsubscript{Eye Contact\textsuperscript{Comfort}} and C\textsubscript{Slap\textsuperscript{Comfort}} ($p=0.039$); C\textsubscript{Stroke\textsuperscript{Comfort}} and C\textsubscript{Slap\textsuperscript{Comfort}} ($p=0.002$); C\textsubscript{Stroke\textsuperscript{Comfort}} and C\textsubscript{Cover Eyes\textsuperscript{Comfort}} ($p=0.017$); C\textsubscript{Stroke\textsuperscript{Comfort}} and C\textsubscript{Flick\textsuperscript{Comfort}} ($p=0.003$); C\textsubscript{Slap\textsuperscript{Comfort}} and C\textsubscript{Kiss\textsuperscript{Comfort}} ($p=0.003$); C\textsubscript{Cover Eyes\textsuperscript{Comfort}} and C\textsubscript{Kiss\textsuperscript{Comfort}} ($p=0.032$); C\textsubscript{Flick\textsuperscript{Comfort}} and C\textsubscript{Kiss\textsuperscript{Comfort}} ($p=0.019$). In addition, for anger, significant differences were found between C\textsubscript{Eye Contact\textsuperscript{Anger}} and C\textsubscript{Kiss\textsuperscript{Anger}} ($p=0.003$); C\textsubscript{Stroke\textsuperscript{Anger}} and C\textsubscript{Cover Eyes\textsuperscript{Anger}} ($p=0.012$); C\textsubscript{Slap\textsuperscript{Anger}} and C\textsubscript{Kiss\textsuperscript{Anger}} ($p=0.024$); C\textsubscript{Cover Eyes\textsuperscript{Anger}} and C\textsubscript{Kiss\textsuperscript{Anger}} ($p=0.001$); C\textsubscript{Flick\textsuperscript{Anger}} and C\textsubscript{Kiss\textsuperscript{Anger}} ($p=0.004$). No other pairwise comparisons reached statistical significance after correction (all adjusted $p\geq.05$).

\subsection{Comparison between Video-Only and Video with Haptic Feedback}

\subsubsection{Arousal analysis}
For arousal, a linear mixed-effects model revealed a significant main effect of haptic condition (including C\textsubscript{Context}, C\textsubscript{Context\textsuperscript{Anger}}, and C\textsubscript{Context\textsuperscript{Comfort}}) ($F(2,527)=139.86$, $p<.001$), as well as a significant interaction ($F(10,527)=5.31$, $p<.001$). Context-averaged marginal comparisons, Bonferroni-corrected over three pairs, showed higher arousal for C\textsubscript{Context\textsuperscript{Anger}} than C\textsubscript{Context\textsuperscript{Comfort}} and C\textsubscript{Context} (both $p<.001$); C\textsubscript{Context\textsuperscript{Comfort}} versus C\textsubscript{Context} was not significant ($p=.075$). These averages do not imply identical effects in each context.

Paired Wilcoxon comparisons within contexts were corrected over 18 pairs per dimension. Anger exceeded comfort in all six contexts and exceeded video only in Eye Contact, Cover Eyes, Flick, Kiss, and Stroke, but not Slap. Comfort differed from video only in Slap; the previously reported Stroke difference did not survive this correction.

\subsubsection{Valence analysis}
For valence, the corresponding mixed model did not detect a context-averaged haptic effect ($F(2,527)=0.82$, $p=.443$), but detected a HapticCondition $\times$ Context interaction ($F(10,527)=5.90$, $p<.001$). None of the three context-averaged marginal contrasts survived Bonferroni correction. Among the 18 corrected within-context paired comparisons, C\textsubscript{Kiss\textsuperscript{Comfort}} differed from C\textsubscript{Kiss}, and C\textsubscript{Context\textsuperscript{Anger}} differed from C\textsubscript{Context\textsuperscript{Comfort}} in Cover Eyes, Kiss, Slap, and Stroke. No anger versus video-only comparison survived this correction. These results do not establish equivalence between conditions or a uniform contextual override.

We defined valence extremity as $D=|\mathrm{Valence}-5|$. This quantity measures distance from neutrality and does not retain positive or negative direction. A context-adjusted mixed model was fitted to all 576 video-containing observations:
\begin{equation}
D \sim \mathrm{HapticCondition}+\mathrm{Context}+(1\mid\mathrm{Participant}).
\end{equation}
Compared with C\textsubscript{Context}, C\textsubscript{Context\textsuperscript{Comfort}} significantly reduced valence deviation ($\beta=-0.41$, $SE=.11$, $t(537)=-3.78$, Bonferroni-adjusted $p<.001$, simultaneous 95\% CI [$-.65$, $-.16$]). In contrast, C\textsubscript{Context\textsuperscript{Anger}} significantly increased valence deviation ($\beta=0.58$, $SE=.11$, $t(537)=5.43$, adjusted $p<.001$, CI [.34, .82]). Participant-level bootstrapping of the context-averaged differences supported the same directions (comfort: [$-.66$, $-.17$]; anger: [.34, .82]).

An extended model including HapticCondition $\times$ Context also detected an interaction ($F(10,527)=3.21$, $p<.001$). The additive-model contrasts therefore summarise effects averaged over the six contexts, rather than a uniform change in every context. These findings concern the extremity of the robot's perceived valence. They do not demonstrate changes in participants' own emotions, cognitive reappraisal, or emotional contagion.

\subsubsection{Dominance analysis}
For dominance, a linear mixed-effects model showed a significant main effect of haptic condition ($F(2,527)=10.60$, $p<.001$), but not an interaction ($F(10,527)=1.16$, $p=.318$). Context-averaged marginal comparisons with Bonferroni correction over three pairs showed higher dominance for C\textsubscript{Context\textsuperscript{Anger}} than C\textsubscript{Context\textsuperscript{Comfort}} ($p<.001$) and C\textsubscript{Context} ($p=.027$). No significant difference was found between C\textsubscript{Context\textsuperscript{Comfort}} and C\textsubscript{Context} ($p=.147$). Within contexts, only anger versus comfort and video only versus comfort in Kiss survived correction over 18 paired comparisons. These tests describe different comparison families and should not be treated as interchangeable.

\subsection{Interaction Effects}

To examine how situational context modulates the interpretation of haptic emotional cues across different affective dimensions, we fitted a unified linear mixed-effects model to each dependent variable.
\begin{equation}
\setlength{\abovedisplayskip}{3pt}
\setlength{\belowdisplayskip}{3pt}
\begin{aligned}
Y_{ip}
&=
\beta_0
+ \beta_1 \,\text{Haptic}_i
+ \beta_2 \,\text{Context}_i + \\
&\quad
\beta_3 \,(\text{Haptic}_i \times \text{Context}_i)
+ u_{0p}
+ \varepsilon_{ip}
\end{aligned}
\end{equation}
where
\begin{equation}
\setlength{\abovedisplayskip}{3pt}
\setlength{\belowdisplayskip}{3pt}
Y_{ip} \in \{\text{Arousal}, \text{Valence}, \text{Dominance}\}.
\end{equation}

In this model, $\text{Haptic}_i$ denotes the haptic emotion condition (comfort vs.\ anger), and $\text{Context}_i$ denotes the situational context conveyed by the video stimulus. The interaction term $\text{Haptic}_i \times \text{Context}_i$ captures whether the interpretation of haptic emotion is modulated by situational context.

Random intercepts were included for participants to account for inter-individual differences:
\begin{equation}
\setlength{\abovedisplayskip}{3pt}
\setlength{\belowdisplayskip}{3pt}
u_{0p} \sim \mathcal{N}(0, \sigma^2_{\text{Participant}}),
\end{equation}
and residual errors were assumed to be normally distributed:
\begin{equation}
\setlength{\abovedisplayskip}{3pt}
\setlength{\belowdisplayskip}{3pt}
\varepsilon_{ip} \sim \mathcal{N}(0, \sigma^2).
\end{equation}

The same model structure was applied separately to arousal, valence, and dominance ratings. Each model used the 384 combined observations (32 participants $\times$ six contexts $\times$ two patterns), excluding video-only and haptics-only trials. Models were estimated using restricted maximum likelihood with sum-to-zero contrasts and Satterthwaite degrees of freedom. The raw filename \texttt{VibroTactile - nothing.mp4} denotes Eye Contact, not an additional no-video context. Haptic differences reported below are marginal contrasts averaged equally across the six contexts; individual reference-context coefficients are not interpreted as overall effects.

\paragraph{Arousal}
As for arousal ratings, the analysis revealed a significant main effect of haptic emotion ($F(1,341)=297.79$, $p<.001$). A significant main effect of context was also observed ($F(5,341)=6.77$, $p<.001$). Anger exceeded comfort by an average of 2.76 points (95\% CI [2.45, 3.08]). The interaction was not significant ($F(5,341)=0.51$, $p=.766$). This suggests a broadly similar anger--comfort difference across the tested contexts, while leaving detectable contextual variation in arousal. It does not negate the interaction obtained when video-only trials are included.

\paragraph{Valence}
The results for valence ratings revealed a significant main effect of context ($F(5,341)=130.47$, $p<.001$), as well as a significant Haptic $\times$ Context interaction ($F(5,341)=9.22$, $p<.001$). The context-averaged haptic contrast was not ($F(1,341)=0.005$, $p=.945$). Mean anger-minus-comfort differences changed direction across contexts: $-1.22$ in Cover Eyes, $-.88$ in Slap, $-.72$ in Flick, $+.13$ in Eye Contact, $+1.50$ in Kiss, and $+1.13$ in Stroke. A single global negative-valence effect of anger would therefore misrepresent the observed pattern.

\paragraph{Dominance}
The dominance model revealed a significant main effect of haptic emotion ($F(1,341)=22.51$, $p<.001$). Context also significantly influenced dominance ratings ($F(5,341)=16.38$, $p<.001$). Anger exceeded comfort by an average of 1.04 points (95\% CI [.61, 1.47]). The interaction was not significant ($F(5,341)=1.81$, $p=.110$). Dominance therefore depended on both contextual and haptic information. Evidence about its interaction was sensitive to the covariance structure and response model, as detailed below.

\paragraph{Sensitivity analysis.}
To assess the robustness of the dimension-specific findings, we fitted additional mixed-effects models with alternative random-effects structures and ordinal response models. Allowing participant-specific haptic slopes yielded results consistent with the primary analysis: haptic effects remained significant for arousal ($p<.001$) and dominance ($p=.001$), but not for context-averaged valence ($p=.953$). The Haptic $\times$ Context interaction remained significant for valence ($p<.001$), but not for arousal ($p=.649$) or dominance ($p=.084$).

When a participant-by-context random intercept was additionally included, the valence interaction remained significant ($p<.001$), while the arousal interaction remained nonsignificant ($p=.365$). However, the dominance interaction became significant ($F(5,155)=3.23$, $p=.008$), although the context-averaged dominance difference remained significant ($p=.001$). Cumulative-logit mixed models similarly identified interactions for valence ($\chi^2(5)=68.33$, $p<.001$) and dominance ($\chi^2(5)=12.01$, $p=.035$), but not arousal ($\chi^2(5)=3.46$, $p=.630$). When video-only trials were included, ordinal-model interactions were significant for arousal and valence (both $p<.001$), but not dominance ($\chi^2(10)=14.15$, $p=.166$).

Overall, the context-dependent valence interaction was robust across model specifications, whereas evidence for a dominance interaction was sensitive to the random-effects structure and response model. The arousal difference between haptic patterns remained relatively consistent across contexts in the combined-condition analyses.

\section{Multimodal Affective Prediction Model}

\subsection{Problem Formulation} 
 
This study investigates the affective integration under multimodal stimulation, where visual and haptic stimuli are presented either in isolation or jointly. Affective responses are measured along three dimensions: arousal, valence, and dominance, which are widely used as compact representations in affective science \cite{bradley1994measuring}\cite{mehrabian1996pleasure}. The formulation aims to establish a principled framework that relates unimodal affective responses to judgements formed under combined multimodal conditions.

Let $p$ denote a participant. Each trial corresponds to the presentation of a stimulus condition followed by affective ratings. For a given trial, the affective response is 
\begin{equation}
\setlength{\abovedisplayskip}{3pt}
\setlength{\belowdisplayskip}{3pt}
\mathbf{Y} = (Y_A, Y_V, Y_D),
\end{equation}
where $Y_A$, $Y_V$, and $Y_D$ denote arousal, valence, and dominance, respectively. Ratings are collected on a 1 to 9 scale. For modeling purposes, the three dimensions are treated as independent conditional on the participant and stimulus condition, allowing them to be analyzed separately.
 
\textbf{Unimodal Affective Ratings}.
Affective ratings are collected under two unimodal conditions. In the video-only condition, a participant observes a video stimulus $V_i$ without haptic input and reports ratings along arousal, valence, and dominance, denoted as $(A^{V}, V^{V}, D^{V})$. In the vibration-only condition, the participant receives a vibrotactile stimulus $H_j$ without visual context and reports $(A^{H}, V^{H}, D^{H})$.
  
These unimodal ratings are treated as observed feature values. They reflect the affective judgements formed when each modality is presented in isolation and serve as the inputs for modelling affective integration under combined stimulation.

\textbf{Multimodal Affective Integration}.
In the combined condition, participants first observed the contextual video and then received the corresponding vibration stimulus, and they subsequently reported affective ratings $(A^{VH}, V^{VH}, D^{VH})$. Multimodal affective integration is formulated as a prediction problem that maps unimodal ratings to multimodal judgements. For each combined-condition trial, the input vector is defined as
\begin{equation}
\setlength{\abovedisplayskip}{3pt}
\setlength{\belowdisplayskip}{3pt}
\mathbf{x} =
[A^{V}, V^{V}, D^{V}, A^{H}, V^{H}, D^{H}],
\end{equation}
and the target output is 
\begin{equation}
\setlength{\abovedisplayskip}{3pt}
\setlength{\belowdisplayskip}{3pt}
\mathbf{y} =
[A^{VH}, V^{VH}, D^{VH}].
\end{equation} 
All ratings are analyzed on the original 1-9 scale and treated as continuous variables, following common practice in affective computing when modeling graded affective judgements \cite{tsonos2008methodology}.
The learning objective is to estimate a function $f$ such that 
\begin{equation}
\setlength{\abovedisplayskip}{3pt}
\setlength{\belowdisplayskip}{3pt}
\hat{\mathbf{y}} = f(\mathbf{x}).
\end{equation} 
where $f$ is instantiated by different models in the later section.

\subsection{Mixture-of-Experts Fusion Model}
 
The problem formulation defines multimodal affective prediction as a mapping from unimodal affective ratings to judgements under combined stimulation. A simple instantiation of this mapping is a linear model with fixed weights, assuming that the contribution of visual and haptic information remains constant across trials. 
However, affective judgements are sensitive to situational context, and the influence of each modality may vary depending on the specific combination of visual content and tactile stimulation. To capture this variability, we introduce a mixture-of-experts fusion (MoEFusion) model.  
Instead of enforcing a single global fusion rule, MoEFusion allows the contributions of visual and haptic inputs to vary across trials as a function of the observed unimodal ratings.

\textbf{Model input}.
MoEFusion contains two expert modules, a video expert $E_v$ and a haptic expert $E_h$. The two experts share the same multilayer perceptron (MLP) architecture, using two fully connected (FC) layers to avoid over-parameterisation, given the small dataset. 
The video expert maps the video-only affective ratings to a video representation $\mathbf{z}^{V}$:
\begin{equation}
\setlength{\abovedisplayskip}{3pt}
\setlength{\belowdisplayskip}{3pt}
\mathbf{z}^{V} = E_{v}(V_i) = E_{v}(A^{V}, V^{V}, D^{V}),
\end{equation}
Similarly, the haptic expert maps the haptic-only affective ratings to a vibrotactile representation $\mathbf{z}^{H}$:
\begin{equation}
\setlength{\abovedisplayskip}{3pt}
\setlength{\belowdisplayskip}{3pt}
\mathbf{z}^{H} = E_{h}(H_j) = E_{h}(A^{H}, V^{H}, D^{H}),
\end{equation}

\textbf{Gating network}. 
A gating network $G(\cdot)$, which is an MLP with two FC layers followed by a sigmoid activation, is introduced to compute an input-dependent fusion weight $g$ based on the multimodal context. 
\begin{equation}
\setlength{\abovedisplayskip}{3pt}
\setlength{\belowdisplayskip}{3pt}
g = G(V_i, H_j),
\quad g\in(0,1).
\end{equation} 

\textbf{Gated fusion and prediction network}.
The fused representation is composed of expert representations:
\begin{equation}
\setlength{\abovedisplayskip}{3pt}
\setlength{\belowdisplayskip}{3pt}
\mathbf{z} = g\,\mathbf{z}^{V} + (1-g)\,\mathbf{z}^{H}.
\end{equation}
Then, a prediction network $P(\cdot)$ consisting of a three-layer MLP maps the fused representation to the final prediction $\hat{\mathbf{y}}$.
\begin{equation}
\setlength{\abovedisplayskip}{3pt}
\setlength{\belowdisplayskip}{3pt}
\hat{\mathbf{y}} = {P}(\mathbf{z}), 
\quad \hat{\mathbf{y}}\in\mathbb{R}^{3}.
\end{equation}  
Overall, MoEFusion implements an input-conditioned fusion mechanism. The gating network determines the relative contribution of video and haptic representations, and the fused representation is subsequently transformed into the predicted affective ratings under the combined condition.

\subsection{Dataset, Baselines, Experimental Setup, and Metrics}

Each participant completed 6 video-only trials, 2 vibration-only trials, and 12 combined trials, resulting in 20 trials per participant. The dataset comprised 32 participants and 384 combined-condition samples.

The baselines cover linear, regularized, robust, and generic nonlinear regression. Linear Regression (LinearReg) assumes a fixed linear relationship between unimodal ratings and combined-condition affective judgements.
Ridge Regression extends linear regression with $\ell_2$ regularization to improve stability under correlated unimodal inputs \cite{hoerl1970ridge}.
Huber Regression replaces the squared loss with a robust loss function to reduce sensitivity to outliers in affective ratings \cite{huber1992robust}.
Support Vector Regression (SVR) models nonlinear relationships in the unimodal rating space using a margin-based objective \cite{smola2004tutorial}.
Kernel Ridge Regression (KRR) combines ridge regression with kernel-based nonlinear mappings, emphasizing globally smooth regression functions \cite{murphy2012machine}.

All models are evaluated using participant-level 4-fold cross-validation to assess generalization to unseen individuals. In each fold, models are trained on data from 24 participants and tested on the remaining 8. Participant and stimulus identifiers are used exclusively for data partitioning and are not used in model training. 
MoEFusion is trained using the AdamW optimizer \cite{adamw} with a learning rate of 1e-4 for 200 epochs and a batch size of 16. Linear and kernel-based baselines are trained using their standard optimization procedures.

Model performance is assessed using mean absolute error (MAE), root mean squared error (RMSE), and Pearson correlation coefficient. Metrics are computed separately for each affective dimension and macro-averaged across dimensions to ensure equal weighting. The dataset, source code, and models are available on the project homepage.

\subsection{Results and Analysis} 

\begin{table}[b] 
\renewcommand\tabcolsep{3pt} 
% \tabcolsep 是 LaTeX 表格中：每一列左右两侧的“内边距
% \setlength{\tabcolsep}{2.5pt} 意思是：
% 把每一列左右的空白间距，设为 2.5pt
% 总额外宽度 = 12 × 2 × 2.5pt = 60pt ≈ 2.1cm（padding）”宽度。
\centering
\caption{4-fold cross-validation results. Lower MAE and RMSE and higher Correlation indicate better performance.}  
\begin{tabular}{   
	p{1.5cm}<{\centering}| 
    p{2.2cm}<{\centering}| 
    p{2.2cm}<{\centering}| 
    p{2.2cm}<{\centering}
    }
% \toprule[1pt] %最上面表格的粗细
\hline
\textbf{Model} & \textbf{MAE} & \textbf{RMSE} & \textbf{Correlation} \\
\hline
LinearReg      & $1.6276\pm 0.0408$ & $2.0069 \pm 0.0556$ & $0.5526 \pm 0.0355$ \\
Ridge          & $1.6276 \pm 0.0409$ & $2.0063 \pm 0.0557$ & $0.5527 \pm 0.0357$ \\
Huber          & $1.6185 \pm 0.0475$ & $2.0306 \pm 0.0585$ & $0.5514 \pm 0.0334$ \\
SVR      & $1.6571 \pm 0.0600$ & $2.1339 \pm 0.0712$ & $0.5368 \pm 0.0339$ \\
KRR     & $1.6947 \pm 0.0478$ & $2.0937 \pm 0.0707$ & $0.5259 \pm 0.0553$ \\
\hline
MoEFusion & $\mathbf{1.5797} \pm 0.0461$ & $\mathbf{1.9727} \pm 0.0663$ & $\mathbf{0.5720} \pm 0.0425$ \\
\hline
\end{tabular}\label{Yuanbo_model}
\end{table}

Table~\ref{Yuanbo_model} summarizes the predictive performance of all evaluated models under 4-fold cross-validation. Results are reported as mean and standard deviation across folds, reflecting variability induced by different participant-level splits.

Across linear baselines, ordinary least squares linear regression and ridge regression show close performance, indicating that the unimodal rating features are well conditioned and that explicit $\ell_2$ regularization does not substantially affect model behaviour in this setting.
Huber regression slightly reduces MAE but does not improve RMSE or correlation, suggesting that extreme values or isolated outliers are not the primary source of prediction error. 
Kernel-based regression models do not improve performance relative to linear baselines. SVR using the RBF kernel results in higher prediction error and lower correlation, while KRR further reduces performance, particularly in terms of correlation.  
These results indicate that introducing globally smooth nonlinear transformations over unimodal rating features does not lead to improved prediction of combined-condition affective judgements.

MoEFusion demonstrated superior performance across all evaluation metrics. Compared to linear regression, MoEFusion reduced MAE and RMSE and achieved higher correlation coefficients. While its performance variability across different folds was slightly higher than that of linear models, the improvement in average performance remained consistent across all metrics. Table~\ref{tab:moefusion_mean_std} reports lower prediction errors for valence than for arousal or dominance. These within-model differences do not establish superiority over baselines for each dimension. Paired model-difference intervals cannot be recovered from the aggregate means and standard deviations alone.

% Existing manuscript values restored; not independently reproduced from saved predictions.
\begin{table}[t]
\centering
\renewcommand\tabcolsep{3pt} 
% \tabcolsep 是 LaTeX 表格中：每一列左右两侧的“内边距
\caption{Reported cross-validation performance of MoEFusion for each affective dimension (mean $\pm$ SD across four folds).}
\label{tab:moefusion_mean_std}
\begin{tabular}{   
	p{1.5cm}<{\centering}| 
    p{2.2cm}<{\centering}| 
    p{2.2cm}<{\centering}| 
    p{2.2cm}<{\centering}
    }
% \toprule[1pt] %最上面表格的粗细
\hline 
\textbf{Dimension} & \textbf{MAE} & \textbf{RMSE} & \textbf{Corr} \\
\hline
Arousal    & $1.5128 \pm 0.1358$ & $1.9048 \pm 0.1473$ & $0.5510 \pm 0.0653$ \\
Valence    & $1.3911 \pm 0.0667$ & $1.7903 \pm 0.1159$ & $0.7069 \pm 0.0467$ \\
Dominance  & $1.8351 \pm 0.0656$ & $2.2230 \pm 0.0802$ & $0.4582 \pm 0.0722$ \\
\hline
\end{tabular}
\end{table}

\subsection{Model Discussion}
The stability of linear regression and its regularized variants suggests that affective fusion from unimodal ratings is, to a large extent, well approximated by a linear mapping. 
The negligible difference between ordinary least squares and ridge regression further implies that multicollinearity among unimodal rating features does not substantially limit prediction accuracy. The limited effect of Huber regression indicates that residual errors are not primarily driven by a small number of atypical trials.
The poor performance of kernel-based models provides further insights into the structure of affective fusion. Both SVR and KRR assume that the target function can be expressed as a globally smooth nonlinear transformation of the input space. Observed performance degradation suggests that such smooth nonlinear mappings do not capture departures from linear fusion effectively.
In contrast, the improved performance of MoEFusion highlights the importance of conditional modulation in multimodal affective integration. 
By allowing the relative contributions of visual and haptic information to vary across samples, the model relaxes the assumption of fixed fusion weights. The modest improvement suggests that input-conditioned fusion may capture additional variation in combined affective judgements. The four-fold aggregate results do not exclude overfitting or identify the cause of the gain; further validation is needed to assess its robustness.

Overall, the results suggest that multimodal affective fusion from unimodal ratings is largely linear, but benefits from mechanisms that enable context-dependent modulation of modality contributions rather than from generic smooth nonlinear transformations.

\section{Discussion}
\label{sec:discussion}

This study examined how vibrotactile feedback and situational context jointly shape affective judgements in human--robot interaction. Our findings reveal that touch does not convey a fixed emotional meaning that is simply added to contextual information. Instead, the relative contributions of haptic and contextual cues depend on the affective dimension being judged. Arousal was more strongly associated with haptic feedback, valence was primarily grounded in situational context but modulated by touch, and dominance was associated with both contextual and haptic information. Together, these findings suggest that affective robotic touch should be understood through dimension-specific, situated integration rather than as the transmission of predefined emotional labels.

\subsection{Affective Touch Is Interpretable, but Its Meaning Is Not Fixed}

Addressing RQ1, participants distinguished the anger and comfort vibrotactile patterns when presented without situational information. The two stimuli differed significantly in perceived arousal and valence after correction across the three dimensions, whereas the dominance difference did not survive correction, indicating that vibrotactile patterns derived from human touch expressions can convey distinguishable affective qualities. This finding is consistent with previous research demonstrating the potential of tactile and vibrotactile signals for affective communication \cite{yohanan2012role,hadi2020good}. However, successful discrimination in isolation should not be equated with a fixed correspondence between a haptic pattern and an emotion. How we make sense of touch depends not only on its physical characteristics, but also on the situational context, social relationships, and perceived intentions surrounding the interaction. The same tactile signal may therefore convey different affective meanings depending on when, how, and why it occurs. When the same tactile signals were embedded within different interaction scenarios, their influence varied considerably across affective dimensions. Thus, the relevant question for affective HRI is not only whether emotional information can be encoded through touch, but also how that information is interpreted within a social situation. This distinction extends our previous findings that situational context influences the perception of affective robotic touch \cite{ren2025situated}. The present study demonstrates that contextual influence is not uniform across affective dimensions. Rather than functioning as an independent emotional channel with stable meaning, haptic feedback provides affective information whose contribution depends on the surrounding situation and the judgement being formed.

\subsection{Context Anchors Valence, While Touch Modulates Its Intensity}

Addressing RQ2, the strongest contextual influence emerged for valence. Affiliative situations, such as kissing and stroking, were perceived positively, whereas situations involving potentially negative interactions, such as slapping, were perceived negatively. These patterns remained largely consistent when haptic feedback was introduced, suggesting that situational context provided the primary reference for determining whether the robot's emotional experience was interpreted as positive or negative. Importantly, this does not mean that haptic feedback was irrelevant to valence. The combined-condition mixed-effects analysis revealed a significant interaction between haptic pattern and context, but no context-averaged haptic difference in valence. Relative to video only and averaged across contexts, anger-related haptic feedback increased the absolute deviation of valence ratings from neutrality, whereas comfort-related feedback reduced this deviation. These changes concern valence extremity, not its positive or negative direction, and describe the robot's perceived affect rather than participants' own emotions. These findings suggest that touch can amplify or attenuate the perceived valence of an interaction rather than independently determine its emotional meaning. This distinction challenges approaches that assume stable mappings between tactile patterns and emotional categories. A vibration associated with anger in isolation does not necessarily transform an affiliative interaction into a negatively interpreted experience. Instead, the tactile signal is interpreted in relation to the social event in which it occurs. This interpretation aligns with situated accounts of emotion \cite{mesquita2014emotions} and previous research demonstrating that the meaning of social touch depends on relational and situational information \cite{huisman2017social}. For affective HRI, this suggests that communicating valence requires more than selecting an appropriately labelled tactile pattern. Robots should coordinate haptic behaviours with their actions, the surrounding social situation, and other communicative signals. Otherwise, the intended emotional meaning of tactile feedback may be weakened or reinterpreted when it conflicts with contextual information.

\subsection{Arousal Is More Strongly Associated with Haptic Feedback}

Arousal exhibited a contrasting pattern. Anger-related vibrations consistently produced higher arousal ratings than comfort-related vibrations across situational contexts. Descriptively, introducing haptic feedback reduced variation in context mean arousal ratings. The combined-only models did not detect a haptic-by-context interaction, but context remained significant; when video-only trials were included, an interaction was detected. These results distinguish variation between the two patterns from changes relative to video only. These results suggest that, for the stimuli examined here, perceived arousal was more closely associated with the haptic signal than with the social interpretation of the surrounding situation. Whereas valence involves evaluating the positive or negative meaning of an event, arousal concerns perceived activation and intensity, which may be communicated more directly through the dynamic characteristics of vibrotactile feedback. The contrasting patterns of arousal and valence highlight why affective touch should not be treated as a unitary emotional signal. The same modality can contribute differently depending on the affective dimension being evaluated. In designing affective robotic interactions, the physical properties of tactile feedback may therefore offer a relatively direct means of influencing perceived arousal, whereas communicating positive or negative affect requires greater consideration of situational meaning. For adaptive social robots, this suggests that tactile behaviours should be selected according to the specific affective objective rather than a single predefined emotional category. For example, modulating tactile intensity, temporal dynamics, or rhythm may be useful when targeting perceived activation, while communicating reassurance or positive affect may require coordination with contextual information conveyed through movement, gaze, speech, or preceding interaction.

\subsection{Dominance Depends on Situated Interpretations of Agency and Control}

Dominance revealed a third pattern. The haptics-only dominance difference did not survive correction across the three dimensions. In combined conditions, however, anger was associated with higher average dominance than comfort, and context also contributed to dominance judgements. Interaction evidence was model-dependent: the simpler linear models did not detect an interaction, whereas the participant-by-context covariance model and the ordinal sensitivity model did. Relatively high mean dominance ratings occurred in affiliative scenarios such as kissing and stroking. Within the pleasure--arousal--dominance framework, dominance concerns perceived control, autonomy, and capacity to act rather than simply the intensity of an emotional experience \cite{burgoon2000interactionist}. These qualities may be difficult to infer from brief vibrotactile stimulation alone. Participants may therefore have relied more heavily on the surrounding interaction to interpret whether the robot appeared constrained, socially accepted, or capable of responding to the situation. This interpretation suggests that dominance may require richer and more temporally extended information than either arousal or valence. Whereas tactile dynamics may provide cues to activation and situational meaning may establish emotional valence, perceptions of control may depend on agency, reciprocity, and the unfolding sequence of interaction. Future HRI studies could investigate dominance through interactive situations in which robots initiate, reciprocate, resist, or adapt to touch. Taken together, the different patterns across the three affective dimensions indicate that neither context nor touch universally dominates affective interpretation. Instead, their relative informational contributions depend on the specific dimension being judged.

\subsection{From Behavioural Findings to Adaptive Multimodal Fusion}

Addressing RQ3, the computational results further support the importance of considering how visual and haptic information contribute to combined affective judgements. Linear regression and its regularised variants achieved relatively strong predictive performance, suggesting that much of the relationship between unimodal and multimodal affective judgements can be approximated using a fixed linear mapping. Nevertheless, the proposed MoEFusion model achieved lower prediction errors and higher correlations than the evaluated linear and nonlinear baselines. Although these improvements were modest, they suggest that allowing modality contributions to vary across inputs can improve predictions beyond a uniform fusion strategy. This computational result complements the behavioural findings. The experimental analyses revealed that the relative contribution of haptic and contextual information differs across affective dimensions and, for valence, across situational contexts. The prediction results further demonstrate that an input-conditioned fusion approach can capture additional variation in combined affective judgements compared with fixed-weight models. However, the learned fusion weights should not be interpreted as direct evidence of the psychological mechanisms underlying human multimodal perception. MoEFusion uses participants' unimodal affective ratings rather than raw visual or tactile signals, and its gating mechanism provides a predictive representation rather than a direct measure of perceptual attention or causal modality weighting. The model therefore offers a computational account of how unimodal perceptual responses relate to judgements under combined stimulation, rather than an end-to-end model of affective perception. Future work could investigate whether similar dimension-specific patterns emerge when models learn directly from tactile features, visual interaction cues, and temporally evolving social contexts.

\subsection{Limitations and implications}

\subsubsection{Implications}

The context-dependent nature of tactile communication in HRI \cite{huisman2017social} and the role of situational framing in vibrotactile communication \cite{elliott2009review} motivate three practical implications. First, evaluate haptic patterns within the situations in which they will be used. The same pattern may receive different valence judgements in affiliative and aversive contexts, so an emotion label alone is insufficient for selecting a robot's haptic response. Coordinate haptic feedback with the robot's actions, gaze, speech, and preceding interaction, and assess the combined event.

Second, evaluate arousal, valence, and dominance separately. The two tested patterns consistently differed in arousal, but this does not isolate the effects of intensity, rhythm, or duration. Designers can vary these parameters systematically in subsequent studies while checking whether changes in activation also alter perceived valence or control. Claims about calming, therapy, or emotion regulation additionally require measurements of users' own responses, rather than only ratings of the robot's perceived affect.

Third, test dominance in interactions that make agency and control more explicit, for example when a robot initiates, reciprocates, resists, or adapts to touch. The model-dependent dominance interaction cautions against assuming a fixed contextual mapping. Longer interactions and additional exemplars would help assess whether the observed relationships support reliable design choices beyond this stimulus set.

\subsubsection{Limitations}

Several limitations should be acknowledged. First, the use of video-based situational contexts constrains ecological validity, as participants interpreted touch indirectly rather than through direct embodied interaction. While this approach allowed for controlled manipulation of context, it does not fully capture the multisensory, reciprocal, and temporally extended nature of real-world human–robot touch. Future studies should therefore investigate whether similar patterns of affective interpretation emerge in live, co-present interactions, where bodily engagement, anticipation, and feedback loops may play a stronger role. Second, the participant sample was culturally homogeneous, limiting the generalisability of the findings to populations with different social norms, interpersonal boundaries, and meanings associated with touch. Cultural background is known to shape both touch practices and affective interpretation, and the observed asymmetries across affective dimensions may vary across cultural or social groups. Systematic cross-cultural studies are needed to assess the robustness and generalisability of these effects. Third, the study focused on short, isolated touch events paired with discrete situational contexts. Such a design does not capture how affective meaning may develop across repeated interactions, longer interaction histories, or established human–robot relationships. Dimensions such as dominance, in particular, may require sustained interaction and relational grounding to be meaningfully conveyed, which could not be captured within the present experimental framework.

Finally, this study examined two representative vibrotactile patterns, one associated with anger and the other with comfort. These patterns were selected from previously collected human touch expressions to provide controlled and consistent haptic stimuli across situational contexts. While this design allowed us to examine how the same tactile signals were interpreted in different social situations, each emotional category was represented by only one stimulus. Consequently, the observed differences may reflect the specific physical characteristics of these patterns rather than general properties of anger- or comfort-related touch. Future research should investigate multiple exemplars within each emotional category and systematically vary tactile properties, such as intensity, rhythm, duration, and spatial distribution, to establish whether the observed context-dependent relationships generalise across different haptic expressions.

\section{Conclusion}

This study investigated how situational context and vibrotactile feedback jointly shape the perception of a robot's affective state. Across six video contexts and two selected vibration patterns, arousal differed consistently between the patterns while retaining contextual variation; valence exhibited context-dependent haptic differences; and dominance was associated with both contextual and haptic information, with interaction evidence varying across model specifications. Relative to video only, anger increased and comfort reduced average valence extremity. These findings concern perceived robot affect under sequential video--haptic presentation, rather than regulation of participants' own emotions, and their generalisation to other haptic exemplars remains open.

We further evaluated an input-conditioned mixture-of-experts model that predicts combined affective judgements from unimodal perceptual ratings. Without relying on raw sensory features, this approach models relationships between unimodal and combined ratings. Its reported improvements over conventional regression baselines were modest and support further investigation of adaptive fusion approaches; they do not establish a psychological mechanism or stable superiority beyond the reported evaluation.

Together, these findings contribute to affective human--robot interaction by clarifying how touch can modulate perceived affect within situational contexts. For the design of social robots, expressive haptic behaviours should be evaluated in coordination with situational cues and interaction narratives. Considering affective dimensions separately provides a basis for developing and testing context-aware haptic communication in future robotic systems.

\section{Acknowledgments}

This work is supported by the Flanders AI Research Project 2, and co-funded by the European Union (ERC, Intimate Touch, 101043637). Views and opinions expressed are however those of the author(s) only and do not necessarily reflect those of the European Union or the European Research Council, or other research councils who funded this work. Neither the European Union nor the granting authority can be held responsible for them.

% \section{Appendices}

% If your work needs an appendix, add it before the
% ``\verb|\end{document}|'' command at the conclusion of your source
% document.

% Start the appendix with the ``\verb|appendix|'' command:
% \begin{verbatim}
%   \appendix
% \end{verbatim}
% and note that in the appendix, sections are lettered, not
% numbered. This document has two appendices, demonstrating the section
% and subsection identification method.

\bibliographystyle{ACM-Reference-Format}
\bibliography{references}

% %%
% %% If your work has an appendix, this is the place to put it.

\end{document}